\documentclass[journal, hidelinks]{IEEEtran}
\IEEEoverridecommandlockouts

\usepackage{cite}
\usepackage{orcidlink}
\usepackage{amsmath,amssymb,amsfonts}
\usepackage{bm}
\usepackage{upgreek}
\usepackage{algorithmic}
\usepackage{graphicx}
\usepackage{textcomp}
\usepackage{xcolor}
\usepackage{amsthm}
\newtheorem{proposition}{Proposition}
\newtheorem{theorem}{Theorem}

\usepackage{algorithm}
\usepackage{hyperref}
\usepackage{tikz}
\usetikzlibrary{arrows.meta,positioning,fit,calc}
\usepackage[caption=false,font=footnotesize]{subfig}
\usepackage[acronym,shortcuts]{glossaries}

\newcommand{\rv}{\mathrm{v}}              
\newcommand{\rvec}{\mathbf{v}}            
\newcommand{\rr}{\mathrm{r}}              
\newcommand{\rrvec}{\mathbf{r}}           
\newcommand{\rwvec}{\mathbf{w}}           
\newcommand{\ryvec}{\mathbf{y}}           
\newcommand{\rnvec}{\mathbf{n}}           
\newcommand{\rd}{\mathrm{d}}              
\newcommand{\rdvec}{\mathbf{d}}           
\newcommand{\rth}{\uptheta}               
\newcommand{\rthvec}{\bm{\uptheta}}       

\makeatletter
\def\section{\@startsection{section}{1}{\z@}{2.0ex plus 0.5ex minus 0.5ex}%
{0.7ex plus 0.3ex minus 0ex}{\normalfont\normalsize\centering\scshape}}%
\def\subsection{\@startsection{subsection}{2}{\z@}{2.0ex plus 0.5ex minus 0.5ex}%
{0.5ex plus 0.3ex minus 0ex}{\normalfont\normalsize\itshape}}%
\makeatother
\newacronym{B5G}{B5G}{beyond fifth generation}
\newacronym{6G}{6G}{sixth generation}
\newacronym{AMP}{AMP}{approximate message passing}
\newacronym{PSK}{PSK}{phase-shift keying}
\newacronym{APSK}{APSK}{amplitude and phase-shift keying}
\newacronym{OTAC}{OTAC}{over-the-air computation}
\newacronym{mmWave}{mmWave}{millimeter-wave}
\newacronym{ISAC}{ISAC}{integrated sensing and communications}
\newacronym{OFDM}{OFDM}{orthogonal frequency division multiplexing}
\newacronym{AWGN}{AWGN}{additive white Gaussian noise}
\newacronym{BER}{BER}{bit error rate}
\newacronym{BS}{BS}{base station}
\newacronym{EP}{EP}{expectation propagation}
\newacronym{GaBP}{GaBP}{Gaussian belief propagation}
\newacronym{GSM}{GSM}{generalized spatial modulation}
\newacronym{i.i.d.}{i.i.d.}{independent and identically distributed}
\newacronym{IM}{IM}{index modulation}
\newacronym{LMMSE}{LMMSE}{linear minimum mean squared error}
\newacronym{MAP}{MAP}{maximum a posteriori}
\newacronym{MFB}{MFB}{matched-filter bound}
\newacronym{MIMO}{MIMO}{multiple-input multiple-output}
\newacronym{ML}{ML}{maximum likelihood}
\newacronym{MMSE}{MMSE}{minimum mean squared error}
\newacronym{MP}{MP}{message passing}
\newacronym{MSE}{MSE}{mean squared error}
\newacronym{OD}{OD}{orbital detection}
\newacronym{QAM}{QAM}{quadrature amplitude modulation}
\newacronym{RF}{RF}{radio frequency}
\newacronym{SE}{SE}{state evolution}
\newacronym{SM}{SM}{spatial modulation}
\newacronym{SNR}{SNR}{signal-to-noise ratio}
\newacronym{VAMP}{VAMP}{vector approximate message passing}

\begin{document}

\title{Orbital Detection for Index Modulation}

\author{Shreesal~Shrestha,~\IEEEmembership{Graduate Student Member,~IEEE}, Kuranage~Roche~Rayan~Ranasinghe,~\IEEEmembership{Member,~IEEE}, and~Giuseppe~Thadeu~Freitas~de~Abreu,~\IEEEmembership{Senior Member,~IEEE}%

\thanks{S. Shrestha, K. R. R. Ranasinghe and G. T. F. de Abreu are with the School of Computer Science and Engineering, Constructor University (previously Jacobs University Bremen), Campus Ring 1, 28759 Bremen, Germany (emails: \{shrshrestha, kranasinghe, gabreu\}@constructor.university).}}

\maketitle

\begin{abstract}
\Ac{AMP}-based receivers are promising for multi-user \ac{IM}, since they decouple the users into per-user problems, with each solved by a denoiser that exploits the structure of \ac{IM}.
The Bayes-optimal denoisers commonly used for this purpose, however, evaluate every constellation point for every transmit antenna in every iteration.
Their complexity therefore grows linearly with the constellation size, which becomes a bottleneck for the high-order constellations of modern standards.
\Ac{OD} addresses this bottleneck by keeping the amplitudes of the constellation exactly and treating the phase on each ring as uniform, so that the denoiser operates on the rings of the constellation rather than on its points.
In this paper, we extend \ac{OD} to \ac{IM}, which it fits naturally, since an inactive antenna transmits zero, a ring of radius zero.
By relaxing the discrete prior of the transmit vector to its maximum-entropy counterpart, which keeps the activation patterns and the rings exactly, we derive in closed form a scalar and a block orbital denoiser, the latter exploiting the activation codebook, whose complexity grows with the number of rings instead of the constellation size.
A \ac{SE} analysis shows that this reduction comes at a cost, since the \ac{MSE} of the orbital denoisers decreases only linearly with the noise variance, which raises the fixed point of \ac{AMP} by a factor that depends only on the activation ratio and the system load.
Simulations show that this cost is small for \ac{APSK} at moderate loads, where the orbital denoisers perform close to the Bayes-optimal denoisers at a lower run time, with a gain that grows with the constellation order.
For \ac{QAM}, the orbital denoisers incur a noticeable loss.
\end{abstract}

\begin{IEEEkeywords}
Index modulation, orbital detection, approximate message passing, Bayes-optimal denoising, maximum entropy, state evolution.
\end{IEEEkeywords}

\glsresetall

\section{Introduction}
\label{sec:intro}
Future \ac{6G} wireless systems are expected to connect a massive number of devices, at higher throughput and with better energy efficiency than today \cite{Saad_2020, Rappaport_2019, Uusitalo_2021, Tataria_2021}.
Meeting these demands has motivated research on a variety of technologies.
Massive \ac{MIMO} \cite{Larsson_2014, Huo_2023} uses large antenna arrays to serve many users on the same time and frequency resources, while \ac{mmWave} and terahertz communications \cite{Song_2022, Tripathi_2021} open up large bandwidths at higher frequencies.
At the same time, \ac{6G} is expected to offer more than communication, and functionalities such as \ac{ISAC} \cite{Liu_2022, Zhang_2026, Wild_2021, Wang_2022}, \ac{OTAC} \cite{Wang_2024, Liu_2020, Nazer_2007, Ando_ITJ2025, Rou_ICASSP2026} and localization \cite{Fuhrling_2025_6D, Fuhrling_2025_Ego, Gustafsson_2005, Obeidat_2021} are under active investigation.
Alongside these technologies, the transmission scheme itself is being revisited, in search of ways to convey more information without spending more energy.

One such scheme is \ac{IM} \cite{Basar_2016, Mao_2019, Ishikawa_2018, Cheng_2018, Shamasundar_2022}.
In addition to the transmitted symbols, \ac{IM} conveys information through the choice of which resources are active, such as antennas, subcarriers or time slots \cite{Sugiura_2017, Li_2020}.
These additional bits require no extra transmit power, since they are carried by the inactive resources rather than by additional symbols.
This idea has proven flexible, and \ac{IM} has been combined with \ac{OFDM} \cite{Wen_2016, Wen_2017}, \ac{MIMO} \cite{Wen_2019, Mesleh_2006, Younis_2010} and \ac{ISAC} \cite{Elbir_2024, Ma_2021, Mai_2023}, among others.
In the spatial domain, \ac{SM} \cite{Mesleh_2006} activates a single transmit antenna per channel use, and \ac{GSM} \cite{Wen_2019, Younis_2010, Rou_QSPM_TWC2022} extends this to $k$ out of $M$ antennas, such that the activation pattern and the symbols on the active antennas carry the information together.
Since only the active antennas need \ac{RF} chains, \ac{GSM} also keeps the transmitter simple, which makes it attractive for multi-user uplink systems, where many such users transmit at the same time \cite{Li_2023, Lakshmi_2015}.

This simplicity, however, comes at the expense of the receiver.
The information that \ac{IM} places in the choice of active antennas has to be recovered there, and the receiver must detect, for every user, both the activation pattern and the symbols on the active antennas, while the signals of all users overlap.
With $Q$ patterns and $|\mathcal{X}|^k$ symbol combinations per user, \ac{ML} detection of $U$ users must compare $(Q|\mathcal{X}|^k)^U$ candidates, which quickly becomes infeasible as the number of users grows.
To make detection practical, a range of detectors has been proposed that reduce this search, for instance by pruning unlikely candidates through sphere decoding \cite{Nguyen_2018, Canlin_2022}, by first recovering the set of active antennas via compressive sensing, which shrinks the search to a subset of probable patterns \cite{Xiao_2017, Xiao_2019, An_2022}, or by exchanging messages over the candidate vectors of each user \cite{Rou_2022_Vgabp}.
More recently, it was shown that the enumeration of the codebook can be avoided altogether via a unit vector decomposition of the \ac{IM} signal, which enables detection even for very large systems \cite{Rou_TWC_IM2025}.

For such large systems, \ac{AMP} \cite{Donoho_2010_AMPCS1, Donoho_2010_AMPCS2, Bayati_2011, Maleki_2010} offers a different route.
Instead of reducing the search over the users, \ac{AMP} removes it, by decoupling the multi-user problem into a set of per-user problems.
In each of them, the transmit vector of one user is observed in Gaussian noise, whose variance is tracked across the iterations by \ac{SE} \cite{Bayati_2011, Javanmard_2013, Donoho_2009_SE, Donoho_2010_AMPCS2, Maleki_2010}.
Detection thus reduces to a denoiser for a single user, through which the entire structure of \ac{IM} enters the receiver.
Bayes-optimal denoisers of this kind have been developed for \ac{IM}, treating the antennas (or subcarriers) of a user either one by one \cite{Shengchu_2015, Sui_2021} or jointly through the activation pattern \cite{Shengchu_2015_ADC, Meng_2016, Wei_2019}.

With the search over the users removed, the complexity of \ac{AMP} is largely determined by the denoiser.
To compute its output, a Bayes-optimal denoiser compares the observation with every point of the constellation, and it does so for every antenna of every user, at every iteration.
Its cost thus grows with the constellation size, which becomes a problem as modern standards adopt ever larger constellations, such as the \ac{APSK} constellations of DVB-S2X with up to $256$ points \cite{DVBS2X}.

These large constellations, however, have a structure that can be exploited.
The points of an \ac{APSK} constellation lie on a few concentric rings, share only a handful of amplitudes and differ mainly in their phases.
Most of the comparisons in a Bayes-optimal denoiser are therefore spent on distinguishing phases.
\Ac{OD} \cite{Ranasinghe_2026OD, Ranasinghe_2026ODME} makes use of this, following earlier work on relaxing discrete priors and constraints into continuous ones \cite{Tanahashi_2011, Suresh_2026, Iimori_2021_IDLS, shrestha2026ramp}.
It keeps the amplitudes of the constellation exactly, and replaces the discrete phases on each ring by a uniform phase, which is the maximum-entropy choice.
All points of a ring can then be treated together, such that the cost of the denoiser grows with the number of rings rather than with the number of points.

So far, however, \ac{OD} has only been developed for signals whose entries are all drawn from the constellation.
The transmit vector of \ac{IM} is different, since most of its entries are zero, and the positions of the nonzero entries follow the activation codebook.
At first sight, this seems to call for a different approach, but the two fit together naturally.
An inactive antenna transmits zero, and zero is simply a ring of radius zero.
Whether an antenna is active thus becomes a question of amplitude, which \ac{OD} keeps exactly, while only the phases of the active entries are relaxed.
\Ac{OD} can therefore keep the full structure of the \ac{IM} transmit vector, while its cost still grows with the number of rings rather than with the constellation size.

Building on this observation, we develop orbital denoisers for multi-user \ac{IM} with \ac{AMP}.
Our contributions are as follows.
\begin{itemize}
\item We formulate scalar and block orbital priors for \ac{IM} as maximum-entropy relaxations of the discrete priors, which keep the activation patterns and the rings exactly and treat the phase on each ring as uniform.
\item Under these priors, we derive scalar and block orbital denoisers in closed form, whose complexity grows with the number of rings rather than with the constellation size.
\item We analyze the price of this relaxation inside \ac{AMP} via \ac{SE}, and show that the \ac{MSE} of the orbital denoisers decreases linearly rather than exponentially with the noise variance, which raises the fixed point of \ac{AMP} by a factor that depends only on the activation ratio and the system load.
\item We confirm these findings by simulations for \ac{APSK} and \ac{QAM}, in which the orbital denoisers are compared with the Bayes-optimal denoisers, \ac{ML} detection, vector \ac{GaBP} \cite{Rou_2022_Vgabp} and the \ac{MFB} in terms of \ac{BER}, complexity and run time.
\end{itemize}

\textit{Notation:}
Scalars, vectors and matrices are denoted by lowercase, bold lowercase and bold uppercase letters, respectively, and sets by calligraphic letters, with $|\mathcal{S}|$ the cardinality of $\mathcal{S}$.
Random variables are written upright and their realizations in italic, \textit{e.g.}, $\rvec$ and $\bm{v}$.
The transpose and Hermitian transpose are denoted by $(\cdot)^{\mathrm{T}}$ and $(\cdot)^{\mathrm{H}}$, the magnitude and phase of a complex number by $|\cdot|$ and $\angle\cdot$, and the Euclidean norm by $\|\cdot\|$.
$\mathcal{CN}(\bm{\mu}, \bm{\Sigma})$ denotes the circularly symmetric complex Gaussian distribution, and $\mathbb{E}[\cdot]$ and $\Pr(\cdot)$ the expectation and probability.

\section{System Model}
\label{sec:sysmodel}

\subsection{Uplink Signal Model}
We consider an uplink multi-user \ac{MIMO} system with $U$ users, each equipped with $M$ transmit antennas, and a \ac{BS} equipped with $N$ receive antennas.
The received signal is
\begin{equation}
\ryvec = \sum_{u=1}^{U}\bm{H}_u\rvec_u + \rnvec = \bm{H}\rvec + \rnvec \in \mathbb{C}^{N},
\label{eqn:rx}
\end{equation}
where $\rvec_u \in \mathbb{C}^{M}$ is the \ac{IM} transmit vector of user $u$, $\bm{H} \triangleq [\bm{H}_1, \dots, \bm{H}_U] \in \mathbb{C}^{N\times MU}$ and $\rvec \triangleq [\rvec_1^{\mathrm{T}}, \dots, \rvec_U^{\mathrm{T}}]^{\mathrm{T}}$ are the stacked channel and signal, and $\rnvec \sim \mathcal{CN}(\bm{0}, N_0\bm{I}_N)$ is \ac{AWGN}.
The channel follows \ac{i.i.d.} Rayleigh fading, $[\bm{H}_u]_{n,m} \sim \mathcal{CN}(0,1)$, and its realization $\bm{H}$ is perfectly known at the \ac{BS}.

\subsection{Data Constellation and its Rings}
The data symbols are drawn equiprobably from a unit-energy constellation $\mathcal{X} \subset \mathbb{C}$, such as \ac{APSK} or \ac{QAM}, with $\mathbb{E}[|\rd|^2] = 1$ and $0 \notin \mathcal{X}$.
Let $\rho_1 < \cdots < \rho_L$ be the $L \leq |\mathcal{X}|$ distinct amplitudes of $\mathcal{X}$, which partition it into the rings
\begin{equation}
\mathcal{X}_\ell \triangleq \{ d \in \mathcal{X} \,|\, |d| = \rho_\ell \}, \quad p_\ell \triangleq \frac{|\mathcal{X}_\ell|}{|\mathcal{X}|}, \quad \ell = 1,\dots,L,
\label{eqn:rings}
\end{equation}
where $p_\ell = \Pr(|\rd| = \rho_\ell)$ is the probability that a symbol lies on ring $\ell$.
For instance, the DVB-S2 $16$-\ac{APSK} constellation has $L=2$ rings, and $16$-\ac{QAM} has $L=3$.

\subsection{Index-Modulated Transmit Signal}
Each user $u$ activates $k < M$ of its antennas according to a pattern $\mathcal{A}_u \subset \{1, \dots, M\}$, drawn uniformly from a codebook
\begin{equation}
\mathcal{Q} \triangleq \{\mathcal{S}_1, \dots, \mathcal{S}_Q\}, \qquad |\mathcal{S}_q| = k, \qquad Q = 2^{\lfloor\log_2\binom{M}{k}\rfloor}.
\label{eqn:codebook}
\end{equation}
The codebook is balanced, \textit{i.e.}, every antenna appears in exactly $kQ/M$ patterns, such that every antenna is active with the same probability
\begin{equation}
\Pr(m \in \mathcal{A}_u) = \frac{k}{M} \triangleq \nu.
\label{eqn:nu}
\end{equation}
A symbol is radiated on each active antenna, yielding the $k$-sparse transmit vector
\begin{equation}
\rvec_u = \sqrt{E_v}\sum_{m\in\mathcal{A}_u} \rd_{u,m}\,\bm{e}_m,
\label{eqn:datavec}
\end{equation}
where $\bm{e}_m$ is the $m$-th column of the $M\times M$ identity matrix, the symbols $\rd_{u,m}$ are independent and uniform on $\mathcal{X}$, and $E_v$ is the per-symbol energy.
User $u$ thus conveys $\log_2 Q$ index bits through $\mathcal{A}_u$ and $k\log_2|\mathcal{X}|$ symbol bits through the active symbols.

Since $0 \notin \mathcal{X}$, an entry $\rv_{u,m}$ is zero if and only if antenna $m$ is inactive, and takes values in the augmented alphabet $\mathcal{X}_0 \triangleq \{0\} \cup \sqrt{E_v}\mathcal{X}$.
An inactive entry can thus be viewed as lying on an additional ring of radius zero, and the amplitude of every entry then lies on one of $L+1$ rings, with radii $R_\ell$ and probabilities $\eta_\ell \triangleq \Pr(|\rv_{u,m}| = R_\ell)$ given by
\begin{equation}
\begin{aligned}
&R_0 = 0, && \eta_0 = 1-\nu,\\
&R_\ell = \sqrt{E_v}\rho_\ell, && \eta_\ell = \nu\,p_\ell, \quad \ell = 1,\dots,L.
\end{aligned}
\label{eqn:radial_aug}
\end{equation}
This ring structure describes each entry individually.
Jointly, however, the entries of $\rvec_u$ are dependent, since exactly $k$ of them are active, in a pattern of $\mathcal{Q}$.

\subsection{Denoising Problem Formulation}
\label{sec:problem}
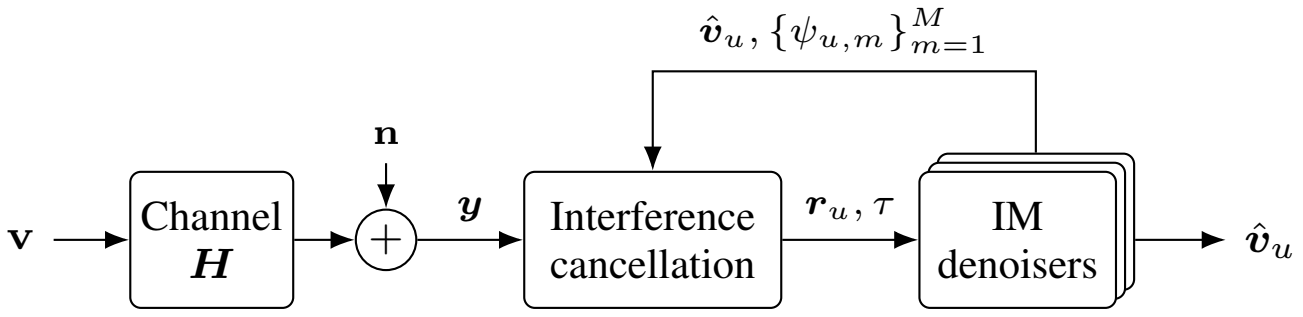
\begin{figure}[t]
\centering
\begin{tikzpicture}[
  >={Latex[length=1.6mm]}, font=\footnotesize,
  blk/.style={draw, rounded corners=2pt, align=center, minimum height=9mm, inner sep=2pt},
  sum/.style={draw, circle, inner sep=0pt, minimum size=4mm},
  lab/.style={font=\scriptsize, align=center},
]
\node (v) at (0,0) {$\rvec$};
\node[blk, minimum width=10mm, right=5mm of v] (H) {Channel\\$\bm{H}$};
\node[sum, right=4mm of H] (s1) {$+$};
\node[lab, above=3mm of s1] (n) {$\rnvec$};
\node[blk, minimum width=17mm, right=7mm of s1] (ic) {Interference\\cancellation};
\node[blk, minimum width=13mm, right=9mm of ic, xshift=1.2mm, yshift=1.2mm, fill=white] (dB) {};
\node[blk, minimum width=13mm, right=9mm of ic, xshift=0.6mm, yshift=0.6mm, fill=white] (dA) {};
\node[blk, minimum width=13mm, right=9mm of ic, fill=white] (den) {\ac{IM}\\denoisers};
\draw[->] (v) -- (H);
\draw[->] (H) -- (s1);
\draw[->] (n) -- (s1);
\draw[->] (s1) -- node[above, lab] {$\bm{y}$} (ic);
\draw[->] (ic) -- node[above, lab] {$\bm{r}_u, \tau$} (den);
\draw[->] (dB.east |- den.east) -- ++(6mm,0) node[right] {$\hat{\bm{v}}_u$};
\coordinate (fbt) at ($(n.north)+(0,2.5mm)$);
\draw[->] (dB.north) |- (fbt -| ic.north) node[pos=0.75, above, lab] {$\hat{\bm{v}}_u, \{\psi_{u,m}\}_{m=1}^{M}$} -- (ic.north);
\end{tikzpicture}
\caption{Iterative multi-user receiver with per-user \ac{IM} denoisers. For each user $u = 1, \dots, U$, the observation $\bm{r}_u$ passed to the denoiser is modeled by the decoupled channel \eqref{eqn:decoupled}.}
\label{fig:receiver}
\end{figure}

Iterative multi-user receivers, such as \ac{AMP} \cite{Donoho_2010_AMPCS1, Donoho_2010_AMPCS2, Bayati_2011, Maleki_2010} and its variants \cite{Rangan_2017, Cespedes_2014}, recover $\rvec$ from the realization $\bm{y}$ of \eqref{eqn:rx} by alternating between two stages, as illustrated in Fig.~\ref{fig:receiver}.
An interference-cancellation stage removes, for each user, the contributions of the other users based on their current estimates, and per-user denoisers refine these estimates by exploiting the structure of the transmit vectors.

The central property of these receivers is that the interference-cancellation stage decouples the users.
In the large-system limit with \ac{i.i.d.} channels, the observation passed to the denoiser of user $u$ at each iteration is statistically equivalent to the transmit vector in white Gaussian noise \cite{Bayati_2011},
\begin{equation}
\rrvec_u = \rvec_u + \rwvec_u, \qquad \rwvec_u \sim \mathcal{CN}(\bm{0}, \tau\bm{I}_M),
\label{eqn:decoupled}
\end{equation}
where the effective noise $\rwvec_u$ is independent of $\rvec_u$, and its variance $\tau$, common to all users, comprises the thermal noise and the residual interference, and decreases over the iterations.
For finite dimensions, \eqref{eqn:decoupled} serves as an approximate model, on which the denoisers are designed.

Given a realization $\bm{r}_u$ of $\rrvec_u$ and the variance $\tau$, the denoiser of user $u$ returns the posterior mean $\hat{\bm{v}}_u = \mathbb{E}[\rvec_u\,|\,\bm{r}_u]$, together with the posterior variances $\{\psi_{u,m}\}_{m=1}^{M}$ of its entries, which the interference-cancellation stage uses to update the residual and the effective noise variance for the next iteration.
Computing the posterior mean requires weighing every value an entry can take, namely zero and each of the $|\mathcal{X}|$ constellation points, such that the cost of the denoiser grows linearly with the constellation size, and is incurred for every user in every iteration.
The denoiser is also the only component of the receiver that exploits the structure of $\rvec_u$, and therefore determines its detection performance.

Since \eqref{eqn:decoupled} is the same for all such receivers, the denoiser can be designed and evaluated on the decoupled channel, independently of the receiver in which it is used.
We therefore study it on \eqref{eqn:decoupled}, and drop the user index $u$ hereafter, while its behavior inside \ac{AMP} is analyzed in Section~\ref{sec:se}.

\section{Bayes-Optimal IM Denoisers}
\label{sec:bayes}
On the decoupled channel \eqref{eqn:decoupled}, the estimate minimizing the \ac{MSE} $\mathbb{E}[\|\rvec - \hat{\bm{v}}(\rrvec)\|^2]$ is the posterior mean
\begin{equation}
\hat{\bm{v}} = \mathbb{E}[\rvec \,|\, \bm{r}], \qquad p_{\rvec|\rrvec}(\bm{v} \,|\, \bm{r}) \propto p_{\rrvec|\rvec}(\bm{r} \,|\, \bm{v})\,p_{\rvec}(\bm{v}),
\label{eqn:posterior_mean}
\end{equation}
where, since the noise is independent across entries, the likelihood factorizes as
\begin{equation}
p_{\rrvec|\rvec}(\bm{r} \,|\, \bm{v}) = \prod_{m=1}^{M}\frac{1}{\pi\tau}\,e^{-|r_m - v_m|^2/\tau}.
\label{eqn:likelihood}
\end{equation}
A denoiser that evaluates \eqref{eqn:posterior_mean} exactly under the discrete prior $p_{\rvec}(\bm{v})$ of the transmit vector is called Bayes-optimal.
Existing \ac{MP} receivers for \ac{IM} employ such denoisers \cite{Shengchu_2015, Sui_2021, Shengchu_2015_ADC, Meng_2016, Wei_2019}, which differ in whether the prior treats the entries of $\rvec$ independently or jointly.
We review both below, as they form the baseline for the orbital denoisers proposed in Section~\ref{sec:od}.
For each entry, both compute the probability that it is active and the mean of its symbol if active.

\subsection{Scalar Bayes Denoiser}
\label{sec:bayes_scalar}
The scalar denoiser \cite{Shengchu_2015, Sui_2021} treats the entries independently and uses the marginal of each entry as its prior.
Each entry is thus zero with probability $1-\nu$, and equal to each of the $|\mathcal{X}|$ symbols with probability $\nu/|\mathcal{X}|$, such that
\begin{equation}
p_{\rv_m}(v) = (1-\nu)\,\updelta(v) + \frac{\nu}{|\mathcal{X}|}\sum_{d\in\mathcal{X}}\updelta\big(v - \sqrt{E_v}d\big).
\label{eqn:prior_scalar}
\end{equation}

Whether entry $m$ is active is decided by its activity evidence.
It is the likelihood of $r_m$ if the entry is active, averaged over the symbols, divided by its likelihood if the entry is zero,
\begin{equation}
\omega_m \triangleq \frac{p_{\rr_m}(r_m|\rv_m \neq 0)}{p_{\rr_m}(r_m|\rv_m = 0)}
= \frac{1}{|\mathcal{X}|}\sum_{d\in\mathcal{X}} e^{-(|r_m - \sqrt{E_v}d|^2 - |r_m|^2)/\tau},
\label{eqn:evidence_exact}
\end{equation}
where $\omega_m > 1$ indicates that $r_m$ is better explained by a symbol than by noise.

If entry $m$ is active, all symbols are equally likely a priori.
The posterior probability of symbol $d$, $q_m(d) = \Pr(\rd_m = d \,|\, \rv_m \neq 0, r_m)$, is thus proportional to its likelihood,
\begin{equation}
q_m(d) = \frac{e^{-|r_m - \sqrt{E_v}d|^2/\tau}}{\sum_{d'\in\mathcal{X}}e^{-|r_m - \sqrt{E_v}d'|^2/\tau}}.
\label{eqn:sym_post}
\end{equation}
Averaging over these probabilities yields the mean and the second moment of entry $m$, given that it is active,
\begin{equation}
\mu_m = \sqrt{E_v}\sum_{d\in\mathcal{X}} d\,q_m(d), \quad
s_m = E_v\sum_{d\in\mathcal{X}} |d|^2 q_m(d),
\label{eqn:cond_exact}
\end{equation}
where $\mu_m = \mathbb{E}[\rv_m \,|\, \rv_m \neq 0, r_m]$ and $s_m = \mathbb{E}[|\rv_m|^2 \,|\, \rv_m \neq 0, r_m]$.

By Bayes' rule, the probability that entry $m$ is active is
\begin{equation}
\lambda_m^{\mathrm{sc}} = \frac{\nu\,\omega_m}{1 - \nu + \nu\,\omega_m},
\label{eqn:act_scalar}
\end{equation}
where $\lambda_m^{\mathrm{sc}} = \Pr(\rv_m \neq 0 \,|\, r_m)$.
An inactive entry is zero, and an active entry has mean $\mu_m$ and second moment $s_m$.
The posterior mean and variance of entry $m$ are therefore
\begin{equation}
\hat{v}_m = \lambda_m^{\mathrm{sc}}\mu_m, \qquad
\psi_m = \lambda_m^{\mathrm{sc}}s_m - |\hat{v}_m|^2.
\label{eqn:bayes_scalar}
\end{equation}
Upon termination, the scalar denoiser detects each entry separately.
Entry $m$ is declared active if $\lambda_m^{\mathrm{sc}} > 1/2$, and $r_m$ is then mapped to the nearest point of $\sqrt{E_v}\mathcal{X}$.
Since these decisions ignore the codebook, the detected pattern may not be in $\mathcal{Q}$, which the block denoiser avoids.

\subsection{Block Bayes Denoiser}
\label{sec:bayes_block}
The block denoiser \cite{Meng_2016, Wei_2019, Shengchu_2015_ADC} uses the prior of the whole vector.
The pattern is drawn uniformly from $\mathcal{Q}$, the inactive entries are zero, and the active entries carry independent, equiprobable symbols, such that
\begin{equation}
p_{\rvec}(\bm{v}) = \frac{1}{Q}\sum_{\mathcal{S}\in\mathcal{Q}} \prod_{m\notin\mathcal{S}}\updelta(v_m) \prod_{m\in\mathcal{S}} \frac{1}{|\mathcal{X}|}\sum_{d\in\mathcal{X}}\updelta\big(v_m - \sqrt{E_v}d\big).
\label{eqn:prior_block}
\end{equation}
Each vector allowed by this prior is given by a pattern $\mathcal{S}$ and the symbols $\bm{d}_{\mathcal{S}}$ on its active entries.
Computing the posterior mean \eqref{eqn:posterior_mean} directly would thus require a sum over all $Q|\mathcal{X}|^k$ such vectors.
Since the noise in \eqref{eqn:decoupled} is independent across entries, however, the posterior splits into a part for the pattern and a part for each active symbol, as stated in the following proposition.

\begin{proposition}[Factorized block posterior]
\label{prop:block_post}
Under \eqref{eqn:decoupled} and \eqref{eqn:prior_block}, the posterior of the pattern is
\begin{equation}
\Pr(\mathcal{A} = \mathcal{S} \,|\, \bm{r}) = \frac{\prod_{m\in\mathcal{S}}\omega_m}{\sum_{\mathcal{S}'\in\mathcal{Q}}\prod_{m\in\mathcal{S}'}\omega_m}, \qquad \mathcal{S} \in \mathcal{Q},
\label{eqn:pattern_post_exact}
\end{equation}
and, given the pattern, the active symbols are independent, with the symbol posteriors \eqref{eqn:sym_post},
\begin{equation}
\Pr(\rdvec_{\mathcal{S}} = \bm{d}_{\mathcal{S}} \,|\, \mathcal{A} = \mathcal{S}, \bm{r}) = \prod_{m\in\mathcal{S}} q_m(d_m).
\label{eqn:sym_cond}
\end{equation}
The joint posterior of the pattern and the active symbols thus factorizes as
\begin{equation}
\Pr(\mathcal{A} = \mathcal{S}, \rdvec_{\mathcal{S}} = \bm{d}_{\mathcal{S}} \,|\, \bm{r}) = \Pr(\mathcal{A} = \mathcal{S} \,|\, \bm{r}) \prod_{m\in\mathcal{S}} q_m(d_m).
\label{eqn:joint_post}
\end{equation}
\end{proposition}

\begin{proof}
By Bayes' rule, the posterior of $(\mathcal{S}, \bm{d}_{\mathcal{S}})$ is proportional to its prior $1/(Q|\mathcal{X}|^k)$ times the likelihood \eqref{eqn:likelihood}, in which each active entry contributes $e^{-|r_m - \sqrt{E_v}d_m|^2/\tau}$ and each inactive entry $e^{-|r_m|^2/\tau}$.
Dropping $1/Q$ and dividing by $\prod_{m=1}^{M}e^{-|r_m|^2/\tau}$, both independent of $(\mathcal{S}, \bm{d}_{\mathcal{S}})$, cancels the inactive factors and yields
\begin{equation*}
\Pr(\mathcal{A} = \mathcal{S}, \rdvec_{\mathcal{S}} = \bm{d}_{\mathcal{S}}|\bm{r}) \propto \prod_{m\in\mathcal{S}} f_m(d_m),
\end{equation*}
with $f_m(d) \triangleq \frac{1}{|\mathcal{X}|}e^{-(|r_m - \sqrt{E_v}d|^2 - |r_m|^2)/\tau}$.
Since each factor depends only on its own symbol, summing over $\bm{d}_{\mathcal{S}}$ yields $\prod_{m\in\mathcal{S}}\sum_{d\in\mathcal{X}}f_m(d) = \prod_{m\in\mathcal{S}}\omega_m$ by \eqref{eqn:evidence_exact}, and normalizing over $\mathcal{Q}$ yields \eqref{eqn:pattern_post_exact}.
Dividing the joint posterior by \eqref{eqn:pattern_post_exact} yields the conditional posterior of the symbols, $\prod_{m\in\mathcal{S}} f_m(d_m)/\omega_m$.
In each ratio, $1/|\mathcal{X}|$ and $e^{|r_m|^2/\tau}$ cancel, which leaves $q_m(d_m)$ in \eqref{eqn:sym_post}, and hence \eqref{eqn:sym_cond}.
Multiplying \eqref{eqn:pattern_post_exact} and \eqref{eqn:sym_cond} yields \eqref{eqn:joint_post}.
\end{proof}

Since entry $m$ is active whenever the transmitted pattern contains it, its activity probability $\lambda_m = \Pr(m \in \mathcal{A} \,|\, \bm{r})$ is the sum of the posterior probabilities of these patterns,
\begin{equation}
\lambda_m = \sum_{\mathcal{S}\ni m}\Pr(\mathcal{A} = \mathcal{S} \,|\, \bm{r}).
\label{eqn:act_block}
\end{equation}
With $\lambda_m$ in place of $\lambda_m^{\mathrm{sc}}$, the posterior mean and variance follow as in the scalar case,
\begin{equation}
\hat{v}_m = \lambda_m\mu_m, \qquad \psi_m = \lambda_m s_m - |\hat{v}_m|^2.
\label{eqn:bayes_block}
\end{equation}
Upon termination, the block denoiser detects the most probable pattern, $\hat{\mathcal{A}} = \arg\max_{\mathcal{S}\in\mathcal{Q}}\prod_{m\in\mathcal{S}}\omega_m$, and maps each $r_m$ with $m \in \hat{\mathcal{A}}$ to the nearest point of $\sqrt{E_v}\mathcal{X}$.

Compared with the scalar denoiser, the block denoiser computes the same per-entry quantities $\omega_m$, $\mu_m$ and $s_m$, and differs only in the activity probability.
The scalar denoiser computes it from entry $m$ alone, whereas the block denoiser computes it from all entries through the codebook, which makes it Bayes-optimal under codebook activation.
For \ac{SM} ($k=1$, $Q=M$), it reduces to the structured \ac{AMP} denoiser of \cite{Meng_2016}, which \cite{Wei_2019} extended to \ac{GSM}.
Both denoisers, however, compute the per-entry quantities by a sum over all $|\mathcal{X}|$ constellation points, and this is the cost that the orbital denoisers reduce.

\section{Orbital Priors}
\label{sec:od_prior}
The cost of the Bayes denoisers stems from the sum over all points of the constellation.
The points on a ring, however, have the same amplitude and differ only in their phase.
Following \cite{Ranasinghe_2026OD, Ranasinghe_2026ODME}, we therefore replace the discrete priors \eqref{eqn:prior_scalar} and \eqref{eqn:prior_block} by priors that keep the amplitudes exactly, and with them the zeros and the patterns, but treat the phase on each ring as continuous.
Among all such priors, we choose the one with maximum entropy, which adds no structure beyond the retained amplitudes.
As shown below, this yields a uniform phase on each ring, such that the resulting denoisers operate on the $L$ rings instead of the $|\mathcal{X}|$ points.
Theorems~\ref{thm:entry_maxent} and~\ref{thm:block_maxent} extend the prior of \cite{Ranasinghe_2026ODME} to the zero ring and the codebook.

\subsection{Scalar Orbital Prior}
\label{sec:prior_scalar}
An entry $\rv$ is described by its amplitude $|\rv|$ and its phase $\angle\rv$, where the amplitude takes the value $R_\ell$ with probability $\eta_\ell$ in \eqref{eqn:radial_aug}.
By the chain rule, the entropy of the entry splits into the entropy of its amplitude and the entropy of its phase on each ring, averaged over the rings,
\begin{equation}
H(\rv) = H(|\rv|) + \sum_{\ell=0}^{L}\eta_\ell\, H(\angle \rv \,|\, |\rv| = R_\ell).
\label{eqn:chain_rule}
\end{equation}
On the zero ring, the entry is always zero and has no phase, and the term for $\ell = 0$ vanishes.

To obtain the orbital prior, we keep the amplitude distribution \eqref{eqn:radial_aug}, and with it $H(|\rv|)$, but replace the discrete phase on each non-zero ring by a continuous phase.
The resulting relaxed entry and its phase are denoted by $\tilde{\rv}$ and $\tilde{\rth}$, respectively.
Given $|\tilde{\rv}| = R_\ell$, the phase has a density $\varphi_\ell(\theta)$ on $[-\pi, \pi)$, whose uncertainty is measured by the differential entropy $h(\varphi_\ell) \triangleq -\int_{-\pi}^{\pi} \varphi_\ell(\theta)\ln \varphi_\ell(\theta)\,d\theta$.
Replacing the phase entropies in \eqref{eqn:chain_rule} by $h(\varphi_\ell)$ yields the mixed entropy of the relaxed entry,
\begin{equation}
J(\tilde{\rv}) \triangleq H(|\tilde{\rv}|) + \sum_{\ell=1}^{L}\eta_\ell\, h(\varphi_\ell).
\label{eqn:mixed_entropy}
\end{equation}
Since $J(\tilde{\rv})$ contains differential entropies, its value cannot be compared with $H(\rv)$, and only its maximizer is of interest.

\begin{theorem}[Scalar orbital prior]
\label{thm:entry_maxent}
Among all distributions of $\tilde{\rv}$ with the amplitude distribution \eqref{eqn:radial_aug}, the mixed entropy \eqref{eqn:mixed_entropy} is uniquely maximized by
\begin{equation}
p_{\tilde{\rv}}(\tilde{v}) = (1-\nu)\,\updelta(\tilde{v}) + \nu\sum_{\ell=1}^{L}p_\ell\,\frac{\updelta(|\tilde{v}| - R_\ell)}{2\pi R_\ell}.
\label{eqn:entry_prior}
\end{equation}
The scalar orbital prior thus places a point mass at the origin, and spreads the probability of each non-zero ring uniformly over its circle.
\end{theorem}

\begin{proof}
The amplitude distribution fixes $H(|\tilde{\rv}|)$ and the weights $\eta_\ell$ in \eqref{eqn:mixed_entropy}, such that each $h(\varphi_\ell)$ can be maximized separately.
For a phase $\tilde{\rth}$ with density $\varphi_\ell$, the entropy is the expectation $h(\varphi_\ell) = \mathbb{E}[\ln \mathrm{x}]$ of the random variable $\mathrm{x} \triangleq 1/\varphi_\ell(\tilde{\rth})$.
Since the logarithm is concave, Jensen's inequality yields
\begin{equation*}
h(\varphi_\ell) = \mathbb{E}[\ln \mathrm{x}] \leq \ln\mathbb{E}[\mathrm{x}] = \ln\int_{-\pi}^{\pi} \varphi_\ell\,\frac{1}{\varphi_\ell}\,d\theta = \ln(2\pi).
\end{equation*}
Equality holds if and only if $\mathrm{x}$ is constant, that is, for the uniform density $\varphi_\ell = 1/(2\pi)$.
On ring $\ell$, the relaxed entry is thus $R_\ell e^{j\tilde{\rth}}$ with $\tilde{\rth}$ uniform, whose density on $\mathbb{C}$ is $\updelta(|\tilde{v}| - R_\ell)/(2\pi R_\ell)$, with $2\pi R_\ell$ the circumference of the ring.
Weighting the rings by $\eta_\ell$, with the point mass at the origin for $\ell = 0$, yields \eqref{eqn:entry_prior}.
\end{proof}

Compared with \eqref{eqn:prior_scalar}, the orbital prior keeps the zero point and the ring probabilities, and replaces only the symbols on each ring by a uniform phase.
Inactive entries are thus modeled exactly, and only the phases of the active entries are relaxed.
The zero point also fits this picture, since a uniform circle of radius $R \to 0$ collapses onto the origin.

\subsection{Block Orbital Prior}
\label{sec:prior_block}
Under codebook activation, the entries are dependent, and the relaxation is therefore applied to the whole vector.
Each transmit vector is described by its pattern $\mathcal{A}$, the ring labels $\bm{\ell} \triangleq (\ell_m)_{m\in\mathcal{A}}$ of its active entries, with $\ell_m \in \{1, \dots, L\}$, and their phases $\rthvec_{\mathcal{A}} \triangleq (\rth_m)_{m\in\mathcal{A}}$.
A realization with pattern $\mathcal{S}$, ring labels $\bm{l}$ and phases $\bm{\theta}$ is thus
\begin{equation}
\bm{v} = \sum_{m\in\mathcal{S}} R_{l_m} e^{j\theta_m}\bm{e}_m.
\label{eqn:amp_phase_split}
\end{equation}
The pattern and the ring labels determine the amplitudes $|v_1|, \dots, |v_M|$ of all entries, and, since $0 \notin \mathcal{X}$ and the radii are distinct, the amplitudes in turn determine the pattern and the ring labels.
Under \eqref{eqn:prior_block}, the pair $(\mathcal{A}, \bm{\ell})$ takes one of $QL^k$ values, hereafter called cases, with probability
\begin{equation}
\Pr(\mathcal{A} = \mathcal{S}, \bm{\ell} = \bm{l}) = \frac{1}{Q}\prod_{m\in\mathcal{S}} p_{l_m}.
\label{eqn:radial_law}
\end{equation}
As in the scalar case, we keep this distribution, and with it the patterns, the zeros and the rings, and relax only the phases.

For each case $(\mathcal{S}, \bm{l})$, we replace the discrete active phases by continuous phases with a joint conditional density $\varphi_{\mathcal{S},\bm{l}}(\theta_1, \dots, \theta_k)$.
The resulting relaxed vector and its active phases are denoted by $\tilde{\rvec}$ and $\tilde{\rthvec}_{\mathcal{A}}$, respectively.
Since each phase lies on the unit circle $\mathbb{T}$, the $k$ phases jointly lie on the $k$-dimensional torus
\begin{equation}
\mathbb{T}^k \triangleq \underbrace{\mathbb{T} \times \cdots \times \mathbb{T}}_{k\ \text{times}}.
\label{eqn:torus}
\end{equation}
We impose no structure on $\varphi_{\mathcal{S},\bm{l}}$, which allows the phases to be dependent.
As in the scalar case, the chain rule yields the mixed entropy of the relaxed vector,
\begin{equation}
J(\tilde{\rvec}) \triangleq H(\mathcal{A}, \bm{\ell}) + \sum_{\mathcal{S},\bm{l}} \Pr(\mathcal{A} = \mathcal{S}, \bm{\ell} = \bm{l})\; h\big(\varphi_{\mathcal{S},\bm{l}}\big),
\label{eqn:block_entropy}
\end{equation}
where $h(\varphi) \triangleq -\int_{\mathbb{T}^k} \varphi \ln \varphi \, d\bm{\theta}$ is the differential entropy of the phases.
The first term is fixed by \eqref{eqn:radial_law}, and equals $\ln Q + k\,H(p)$, with $H(p) \triangleq -\sum_{\ell} p_\ell \ln p_\ell$.

\begin{theorem}[Block orbital prior]
\label{thm:block_maxent}
Among all distributions of $\tilde{\rvec}$ with the amplitude distribution \eqref{eqn:radial_law}, the mixed entropy \eqref{eqn:block_entropy} is uniquely maximized by
\begin{equation}
p_{\tilde{\rvec}}(\tilde{\bm{v}}) = \frac{1}{Q}\sum_{\mathcal{S}\in\mathcal{Q}} \prod_{m\notin\mathcal{S}}\updelta(\tilde{v}_m) \prod_{m\in\mathcal{S}} \sum_{\ell=1}^{L} p_\ell\,\frac{\updelta(|\tilde{v}_m| - R_\ell)}{2\pi R_\ell}.
\label{eqn:block_prior}
\end{equation}
The block orbital prior is thus \eqref{eqn:prior_block} with each active symbol replaced by a uniform phase on its ring.
\end{theorem}

\begin{proof}
The amplitude distribution fixes $H(\mathcal{A}, \bm{\ell})$ and the case probabilities in \eqref{eqn:block_entropy}, such that each $h(\varphi_{\mathcal{S},\bm{l}})$ can be maximized separately.
For phases $\tilde{\rthvec}_{\mathcal{A}}$ with density $\varphi = \varphi_{\mathcal{S},\bm{l}}$, the entropy is the expectation $h(\varphi) = \mathbb{E}[\ln \mathrm{x}]$ of the random variable $\mathrm{x} \triangleq 1/\varphi(\tilde{\rthvec}_{\mathcal{A}})$.
Since the logarithm is concave, Jensen's inequality yields
\begin{equation*}
h(\varphi) = \mathbb{E}[\ln \mathrm{x}] \leq \ln\mathbb{E}[\mathrm{x}] = \ln\int_{\mathbb{T}^k} \varphi\,\frac{1}{\varphi}\,d\bm{\theta} = k\ln(2\pi),
\end{equation*}
where $(2\pi)^k$ is the volume of $\mathbb{T}^k$.
Equality holds if and only if $\mathrm{x}$ is constant, that is, for the uniform density $\varphi = (2\pi)^{-k} = \prod_{m\in\mathcal{S}}(2\pi)^{-1}$.
For every case, the active phases are thus independent and uniform, and each active entry has the density $\updelta(|\tilde{v}_m| - R_{l_m})/(2\pi R_{l_m})$ of Theorem~\ref{thm:entry_maxent}.
Weighting the cases by \eqref{eqn:radial_law} yields \eqref{eqn:block_prior}.
\end{proof}

Under a balanced codebook, the marginal of each entry under \eqref{eqn:block_prior} is the scalar orbital prior \eqref{eqn:entry_prior}, and the block prior differs from the scalar prior only by the codebook constraint.

\section{Orbital IM Denoisers}
\label{sec:od}
The orbital denoisers extend those of \cite{Ranasinghe_2026OD, Ranasinghe_2026ODME} to \ac{IM}, and follow the steps of Section~\ref{sec:bayes}, with the discrete priors replaced by \eqref{eqn:entry_prior} and \eqref{eqn:block_prior}.
The quantities computed under the orbital priors are denoted by $\tilde{\omega}_m$, $\tilde{\mu}_m$ and $\tilde{s}_m$, to distinguish them from their Bayes counterparts $\omega_m$, $\mu_m$ and $s_m$, while the outputs $\lambda_m^{\mathrm{sc}}$, $\lambda_m$, $\hat{v}_m$ and $\psi_m$ keep their notation.
As in \cite{Ranasinghe_2026OD, Ranasinghe_2026ODME}, we define the concentration and the phase reliability
\begin{equation}
\kappa_{m\ell} \triangleq \frac{2R_\ell|r_m|}{\tau}, \qquad \vartheta(\kappa) \triangleq \frac{I_1(\kappa)}{I_0(\kappa)},
\label{eqn:kappa}
\end{equation}
where $I_n(\kappa) \triangleq \frac{1}{2\pi}\int_{-\pi}^{\pi}e^{\kappa\cos\beta}\cos(n\beta)\,d\beta$.
The concentration $\kappa_{m\ell}$ measures how sharply $r_m$ determines the phase of an entry on ring $\ell$, and $\vartheta(\kappa) \in [0, 1)$ how reliably that phase is known, from $0$ (unknown) to $1$ (exact).

\subsection{Scalar Orbital Denoiser}
\label{sec:od_scalar}
Under \eqref{eqn:entry_prior}, an entry is either zero or equal to $R_\ell e^{j\tilde{\rth}}$ on ring $\ell$, with uniform phase $\tilde{\rth}$.
For a point $R_\ell e^{j\theta}$ on ring $\ell$, the squared distance to the observation is
\begin{equation*}
|r_m - R_\ell e^{j\theta}|^2 = |r_m|^2 + R_\ell^2 - 2R_\ell|r_m|\cos(\theta - \angle r_m).
\end{equation*}
Averaging the likelihood \eqref{eqn:likelihood} over the uniform phase thus yields the likelihood of ring $\ell$,
\begin{equation}
p_{\rr_m}(r_m \,|\, |\tilde{\rv}_m| = R_\ell) = \frac{1}{\pi\tau}\,e^{-(|r_m|^2 + R_\ell^2)/\tau}\,I_0(\kappa_{m\ell}),
\label{eqn:od_lik}
\end{equation}
where $I_0(\kappa_{m\ell})$ is the average of $e^{\kappa_{m\ell}\cos(\theta - \angle r_m)}$ over $\theta$.
Since $R_0 = 0$ and $I_0(0) = 1$, \eqref{eqn:od_lik} also holds for the zero ring, for which it reduces to the likelihood $e^{-|r_m|^2/\tau}/(\pi\tau)$ of an inactive entry.

Whether entry $m$ is active is decided by its orbital activity evidence.
As in \eqref{eqn:evidence_exact}, it is the likelihood of $r_m$ if the entry is active, now averaged over the non-zero rings, divided by its likelihood if the entry is zero,
\begin{equation}
\tilde{\omega}_m \triangleq \frac{p_{\rr_m}(r_m|\tilde{\rv}_m \neq 0)}{p_{\rr_m}(r_m|\tilde{\rv}_m = 0)} = \sum_{\ell=1}^{L}p_\ell\,e^{-R_\ell^2/\tau}I_0(\kappa_{m\ell}).
\label{eqn:evidence}
\end{equation}
Compared with \eqref{eqn:evidence_exact}, the sum over the $|\mathcal{X}|$ symbols is replaced by a sum over the $L$ rings.

Given that entry $m$ is active, its ring and its phase follow from the same ring likelihoods.
Weighting \eqref{eqn:od_lik} by the ring probabilities $p_\ell$ and normalizing over the non-zero rings yields the ring posterior
\begin{equation}
\Pr(|\tilde{\rv}_m| = R_\ell \,|\, \tilde{\rv}_m \neq 0, r_m) = \frac{p_\ell\,e^{-R_\ell^2/\tau}I_0(\kappa_{m\ell})}{\tilde{\omega}_m} \triangleq \hat{p}_{m\ell}.
\label{eqn:ring_post}
\end{equation}
Given the ring, the phase enters the likelihood only through the factor $e^{\kappa_{m\ell}\cos(\theta - \angle r_m)}$, which, normalized over $\theta$, is a von Mises density centered at the observed phase,
\begin{equation}
p_{\tilde{\rth}_m}\big(\theta \,\big|\, |\tilde{\rv}_m| = R_\ell, r_m\big) = \frac{e^{\kappa_{m\ell}\cos(\theta - \angle r_m)}}{2\pi I_0(\kappa_{m\ell})}.
\label{eqn:ring_phase_post}
\end{equation}

These two posteriors yield the mean and second moment of an active entry.
On ring $\ell$, the amplitude is $R_\ell$ and the phase has mean $\mathbb{E}[e^{j\tilde{\rth}_m} \,|\, |\tilde{\rv}_m| = R_\ell, r_m] = \vartheta(\kappa_{m\ell})\,e^{j\angle r_m}$.
The entry thus has mean $R_\ell\,\vartheta(\kappa_{m\ell})\,e^{j\angle r_m}$ and second moment $R_\ell^2$.
Averaging over the rings with \eqref{eqn:ring_post} yields
\begin{equation}
\tilde{\mu}_m = e^{j\angle r_m}\sum_{\ell=1}^{L}\hat{p}_{m\ell}R_\ell\,\vartheta(\kappa_{m\ell}), \quad
\tilde{s}_m = \sum_{\ell=1}^{L}\hat{p}_{m\ell}R_\ell^2,
\label{eqn:cond_od}
\end{equation}
where $\tilde{\mu}_m = \mathbb{E}[\tilde{\rv}_m \,|\, \tilde{\rv}_m \neq 0, r_m]$ and $\tilde{s}_m = \mathbb{E}[|\tilde{\rv}_m|^2 \,|\, \tilde{\rv}_m \neq 0, r_m]$ are the orbital counterparts of $\mu_m$ and $s_m$ in \eqref{eqn:cond_exact}.

With these quantities, the remaining steps are those of the scalar Bayes denoiser, with $\tilde{\omega}_m$, $\tilde{\mu}_m$ and $\tilde{s}_m$ in place of $\omega_m$, $\mu_m$ and $s_m$.
The activity probability \eqref{eqn:act_scalar} becomes
\begin{equation}
\lambda_m^{\mathrm{sc}} = \frac{\nu\,\tilde{\omega}_m}{1 - \nu + \nu\,\tilde{\omega}_m},
\label{eqn:od_act}
\end{equation}
and the posterior mean and variance \eqref{eqn:bayes_scalar} become
\begin{equation}
\hat{v}_m = \lambda_m^{\mathrm{sc}}\tilde{\mu}_m, \qquad \psi_m = \lambda_m^{\mathrm{sc}} \tilde{s}_m - |\hat{v}_m|^2.
\label{eqn:od_scalar}
\end{equation}
Unlike in the Bayes denoiser, however, the phase of an active entry is never resolved onto a constellation point, but remains spread according to \eqref{eqn:ring_phase_post}.
The variance $\psi_m$ therefore retains the noise along the ring, which is the cost of the relaxation.
Upon termination, the pattern is detected as for the scalar Bayes denoiser, with $\lambda_m^{\mathrm{sc}}$ in \eqref{eqn:od_act}.
For each active entry, the ring is detected as $\hat{\ell}_m = \arg\max_{\ell}\hat{p}_{m\ell}$, and $r_m$ is mapped to the point of $\sqrt{E_v}\mathcal{X}_{\hat{\ell}_m}$ closest in phase.

\subsection{Block Orbital Denoiser}
\label{sec:od_block}

\begin{algorithm}[t]
\small
\caption{Orbital IM Denoiser (Scalar or Block)}
\label{alg:od_im}
\begin{algorithmic}[1]
\STATE \textbf{Input:} $\bm{r}$, $\tau$, rings $\{R_\ell, p_\ell\}_{\ell=1}^{L}$, $\nu$, codebook $\mathcal{Q}$
\FOR{$m = 1$ to $M$}
    \STATE Compute $\kappa_{m\ell}$ and $\vartheta(\kappa_{m\ell})$ as in \eqref{eqn:kappa}
    \STATE Compute $\tilde{\omega}_m$ and $\hat{p}_{m\ell}$ as in \eqref{eqn:evidence} and \eqref{eqn:ring_post}
    \STATE Compute $\tilde{\mu}_m$ and $\tilde{s}_m$ as in \eqref{eqn:cond_od}
\ENDFOR
\IF{scalar}
    \STATE Compute $\lambda_m^{\mathrm{sc}}$ for all $m$ as in \eqref{eqn:od_act}
\ELSE
    \STATE Compute $\Pr(\mathcal{A} = \mathcal{S}\,|\,\bm{r})$ as in \eqref{eqn:od_pattern_post}
    \STATE Compute $\lambda_m$ for all $m$ as in \eqref{eqn:od_block_act}
\ENDIF
\STATE Compute $\hat{v}_m$ and $\psi_m$ for all $m$ as in \eqref{eqn:od_scalar} or \eqref{eqn:od_block}
\STATE \textbf{return} $\{\hat{v}_m, \psi_m\}_{m=1}^{M}$
\end{algorithmic}
\end{algorithm}

The block orbital denoiser uses the block orbital prior \eqref{eqn:block_prior}, and thus also exploits the codebook.
Under this prior, a relaxed vector is given by its pattern $\mathcal{S}$, and by the ring labels $\bm{l}$ and phases $\bm{\theta}$ of its active entries.
By Bayes' rule, the posterior of $(\mathcal{S}, \bm{l}, \bm{\theta})$ is proportional to its prior $\frac{1}{Q}\prod_{m\in\mathcal{S}}\frac{p_{l_m}}{2\pi}$ times the likelihood \eqref{eqn:likelihood}.
As in the proof of Proposition~\ref{prop:block_post}, we drop the constant $1/Q$ and divide the likelihood by $\prod_{m=1}^{M}e^{-|r_m|^2/\tau}$.
The inactive entries then cancel, and each active entry contributes the factor
\begin{equation}
g_m(\ell, \theta) \triangleq \frac{p_\ell}{2\pi}\,e^{-R_\ell^2/\tau}\,e^{\kappa_{m\ell}\cos(\theta - \angle r_m)},
\label{eqn:od_factor}
\end{equation}
which depends only on its own ring and phase.
The joint posterior is thus a product of such factors,
\begin{equation}
p_{\mathcal{A},\bm{\ell},\tilde{\rthvec}_{\mathcal{A}}|\rrvec}(\mathcal{S}, \bm{l}, \bm{\theta} \,|\, \bm{r}) \propto \prod_{m\in\mathcal{S}} g_m(l_m, \theta_m).
\label{eqn:od_joint_post}
\end{equation}
Since each factor depends only on its own entry, the rings and phases can be summed out entry by entry.
For each active entry, this yields the orbital evidence, $\sum_{\ell=1}^{L}\int_{-\pi}^{\pi} g_m(\ell, \theta)\,d\theta = \tilde{\omega}_m$.
Normalizing over $\mathcal{Q}$ then yields the pattern posterior
\begin{equation}
\Pr(\mathcal{A} = \mathcal{S} \,|\, \bm{r}) = \frac{\prod_{m\in\mathcal{S}}\tilde{\omega}_m}{\sum_{\mathcal{S}'\in\mathcal{Q}}\prod_{m\in\mathcal{S}'}\tilde{\omega}_m}, \qquad \mathcal{S} \in \mathcal{Q}.
\label{eqn:od_pattern_post}
\end{equation}

Given the pattern, dividing the factor of each active entry by its total yields
\begin{equation}
\frac{g_m(\ell, \theta)}{\tilde{\omega}_m} = \hat{p}_{m\ell}\cdot\frac{e^{\kappa_{m\ell}\cos(\theta - \angle r_m)}}{2\pi I_0(\kappa_{m\ell})},
\label{eqn:od_split}
\end{equation}
which is the conditional ring posterior \eqref{eqn:ring_post} times the phase posterior \eqref{eqn:ring_phase_post}.
Each active entry thus has the same conditional moments $\tilde{\mu}_m$ and $\tilde{s}_m$ as in the scalar case, given in \eqref{eqn:cond_od}.
The two orbital denoisers therefore differ only in how they compute the activity probability.
In the block denoiser, it is the sum of the posterior probabilities of all patterns that contain entry $m$, as in \eqref{eqn:act_block},
\begin{equation}
\lambda_m = \sum_{\mathcal{S}\ni m}\Pr(\mathcal{A} = \mathcal{S} \,|\, \bm{r}),
\label{eqn:od_block_act}
\end{equation}
and the posterior mean and variance follow as
\begin{equation}
\hat{v}_m = \lambda_m\tilde{\mu}_m, \qquad \psi_m = \lambda_m \tilde{s}_m - |\hat{v}_m|^2.
\label{eqn:od_block}
\end{equation}

Upon termination, the block orbital denoiser detects the most probable pattern, $\hat{\mathcal{A}} = \arg\max_{\mathcal{S}\in\mathcal{Q}}\prod_{m\in\mathcal{S}}\tilde{\omega}_m$, and, for each $m \in \hat{\mathcal{A}}$, the ring $\hat{\ell}_m = \arg\max_{\ell}\hat{p}_{m\ell}$ and the point of $\sqrt{E_v}\mathcal{X}_{\hat{\ell}_m}$ closest in phase to $r_m$.
The pattern and ring decisions, and hence the index bits, depend on $\bm{r}$ only through the amplitudes $|r_m|$.
Both orbital denoisers are exact under their orbital priors, and the relaxation of the phases is their only approximation.
Their steps are summarized in Algorithm~\ref{alg:od_im}.

\section{State Evolution Analysis}
\label{sec:se}

We analyze the denoisers inside \ac{AMP} in the large-system limit $N, U \to \infty$, with fixed $M$ and ratio $\delta \triangleq N/(MU)$ of receive to transmit antennas, the inverse of the system load, for the column-normalized channel $\bm{H}/\sqrt{N}$, for which the noise variance becomes $\sigma^2 = N_0/N$.
In each iteration, \ac{AMP} passes $\bm{r}_u = \hat{\bm{v}}_u + \bm{H}_u^{\mathrm{H}}\bm{z}$ to the denoiser of user $u$, where $\bm{z} = \bm{y} - \bm{H}\hat{\bm{v}}$ is the residual, corrected by the Onsager term.
In the large-system limit, $\rrvec_u$ then follows the decoupled channel \eqref{eqn:decoupled}, with a variance $\tau_t$ tracked by \ac{SE} \cite{Bayati_2011, Javanmard_2013, Donoho_2009_SE, Donoho_2010_AMPCS2, Maleki_2010}, provided that the denoiser is Lipschitz and the Onsager term is exact.
The Onsager term requires the average derivative of the denoiser output with respect to its input.
For a posterior-mean denoiser, this derivative need not be computed explicitly.
Since the input enters the posterior only through the Gaussian likelihood \eqref{eqn:likelihood}, differentiating the posterior mean yields $\partial\,\mathbb{E}[\rv_m\,|\,\bm{r}]/\partial r_m = \mathrm{Var}[\rv_m\,|\,\bm{r}]/\tau$ for both the scalar and the block denoisers, such that the average derivative equals $\bar{\psi}/\tau$, which follows from the variances the denoiser already computes.
This uses only the likelihood and not the prior, and hence also holds for the orbital denoisers.

\ac{SE} describes the denoiser only through its per-entry \ac{MSE} on the decoupled channel,
\begin{equation}
\mathrm{MSE}(\tau) \triangleq \frac{1}{M}\,\mathbb{E}\big[\|\hat{\bm{v}} - \rvec\|^2\big],
\label{eqn:mse_fun}
\end{equation}
where $\hat{\bm{v}}$ is the output of the denoiser for $\rrvec = \rvec + \rwvec$ with $\rwvec \sim \mathcal{CN}(\bm{0}, \tau\bm{I}_M)$, and the expectation is taken over the noise and the transmit vector, which is distributed as in \eqref{eqn:prior_block} regardless of the prior assumed by the denoiser.
Starting from the all-zero estimate, the variance evolves as
\begin{equation}
\tau_{t+1} = \sigma^2 + \frac{1}{\delta}\,\mathrm{MSE}(\tau_t), \qquad \tau_1 = \sigma^2 + \frac{\nu E_v}{\delta},
\label{eqn:se}
\end{equation}
where $\sigma^2$ is the thermal noise, and $\mathrm{MSE}(\tau_t)/\delta$ the residual interference.
For a given noise variance $\sigma^2$, \ac{AMP} converges to a fixed point $\tau^\star$, at which the receiver performs as the denoiser on the decoupled channel with variance $\tau^\star$,
\begin{equation}
\tau^\star = \sigma^2 + \frac{1}{\delta}\,\mathrm{MSE}(\tau^\star).
\label{eqn:fp}
\end{equation}

\begin{figure}[t]
\centering
\includegraphics[width=\columnwidth]{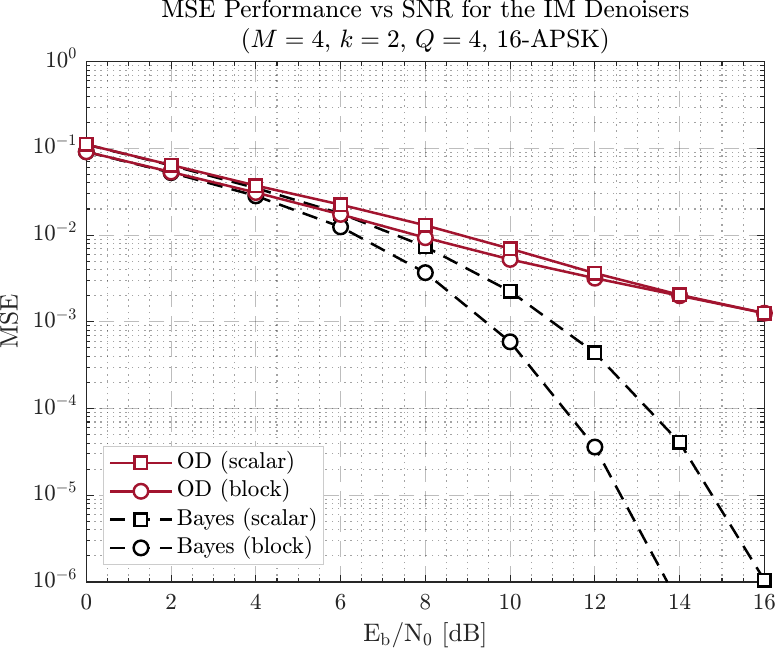}
\vspace{-2em}
\caption{\ac{MSE} of the \ac{IM} denoisers on the decoupled channel \eqref{eqn:decoupled} ($M=4$, $k=2$, $Q=4$, $16$-\ac{APSK}).}
\label{fig:mse_decoupled}
\end{figure}

\begin{figure}[t]
\centering
\includegraphics[width=\columnwidth]{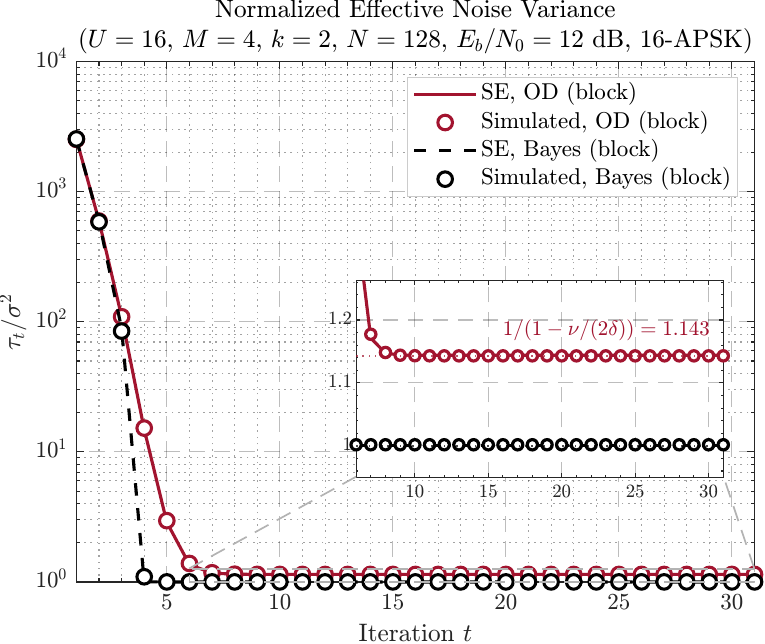}
\vspace{-2em}
\caption{Normalized effective noise variance $\tau_t/\sigma^2$ per \ac{AMP} iteration from \ac{SE} (lines) and simulation (markers) ($U=16$, $M=4$, $k=2$, $N=128$, $\delta=2$, $E_b/N_0=12$~dB, $16$-\ac{APSK}, block denoisers). The inset shows the fixed points \eqref{eqn:fp_od}.}
\label{fig:se}
\end{figure}

\begin{figure*}[t]
\centering
\subfloat{\includegraphics[width=0.49\textwidth]{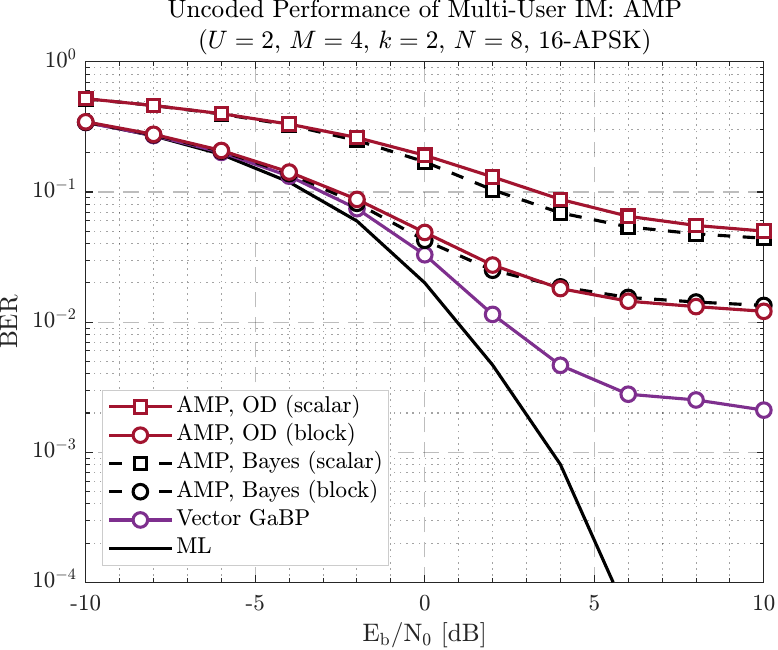}\label{fig:ber_small_a}}\hfill
\subfloat{\includegraphics[width=0.49\textwidth]{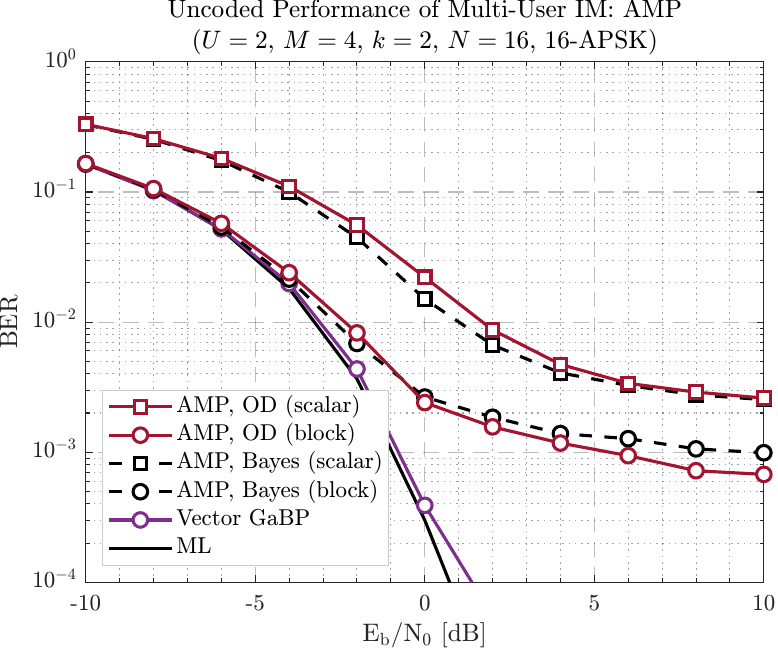}\label{fig:ber_small_b}}
\caption{\ac{BER} of \ac{AMP} with the \ac{IM} denoisers in a small system ($U=2$, $M=4$, $k=2$, $16$-\ac{APSK}), compared with \ac{ML} detection and vector \ac{GaBP}. Left: $N = 8$. Right: $N = 16$.}
\label{fig:ber_small}
\end{figure*}

To compare the two types of denoisers, we consider high \ac{SNR}, where the effective noise variance $\tau$ becomes small.
The fixed point \eqref{eqn:fp} then depends only on how fast the \ac{MSE} of each denoiser decreases as $\tau \to 0$.
The Bayes denoiser knows every point of the constellation and, at low noise, recovers the transmitted point almost certainly.
An error occurs only if the noise moves the observation closer to a different point, which becomes exponentially rare as $\tau$ decreases.
The \ac{MSE} of the Bayes denoiser thus decays exponentially,
\begin{equation}
\mathrm{MSE}_{\mathrm{B}}(\tau) = \mathcal{O}(e^{-c/\tau}),
\label{eqn:mse_bayes}
\end{equation}
where $c > 0$ depends on the minimum distance between the points of $\mathcal{X}_0$.

The orbital denoiser, in contrast, knows the rings of the constellation, but treats the phase on each ring as uniform.
At low noise, it still detects the activity and the ring of each entry almost certainly, but it cannot place the phase of an active entry onto a constellation point.
Its estimate therefore approaches the point on the correct ring at the observed phase, $\hat{v}_m \to R_\ell e^{j\angle r_m}$.
This removes the part of the noise along the radius, but keeps the part along the ring, which carries half of the noise power, $\tau/2$.
Averaging over the fraction $\nu$ of active entries, whose error dominates since that of the inactive entries again vanishes exponentially, yields
\begin{equation}
\mathrm{MSE}_{\mathrm{OD}}(\tau) = \frac{\nu}{2}\,\tau + \mathcal{O}(\tau^2),
\label{eqn:mse_od}
\end{equation}
which decreases only linearly with $\tau$.

Inserting \eqref{eqn:mse_bayes} and \eqref{eqn:mse_od} into \eqref{eqn:fp} yields the fixed points of the two receivers at high \ac{SNR},
\begin{equation}
\tau^\star_{\mathrm{B}} \approx \sigma^2, \qquad \tau^\star_{\mathrm{OD}} \approx \frac{\sigma^2}{1 - \nu/(2\delta)},
\label{eqn:fp_od}
\end{equation}
where the latter requires $\delta > \nu/2$.
The Bayes receiver thus removes all interference.
For the orbital receiver, the noise along the ring re-enters the iteration as interference, since \eqref{eqn:fp} becomes $\tau^\star_{\mathrm{OD}} \approx \sigma^2 + \nu\tau^\star_{\mathrm{OD}}/(2\delta)$.
The orbital receiver therefore operates at an effective \ac{SNR} that is lower by $-10\log_{10}\big(1 - \nu/(2\delta)\big)$\,dB, which depends only on the load and the activation ratio, and grows from $0.58$\,dB at $\delta = 2$ to $1.25$\,dB at $\delta = 1$ for $\nu = 1/2$.
The fixed point \eqref{eqn:fp_od} is verified numerically for $\delta = 2$ in Section~\ref{sec:res_se}.

\begin{figure*}[t]
\centering
\subfloat{\includegraphics[width=0.49\textwidth]{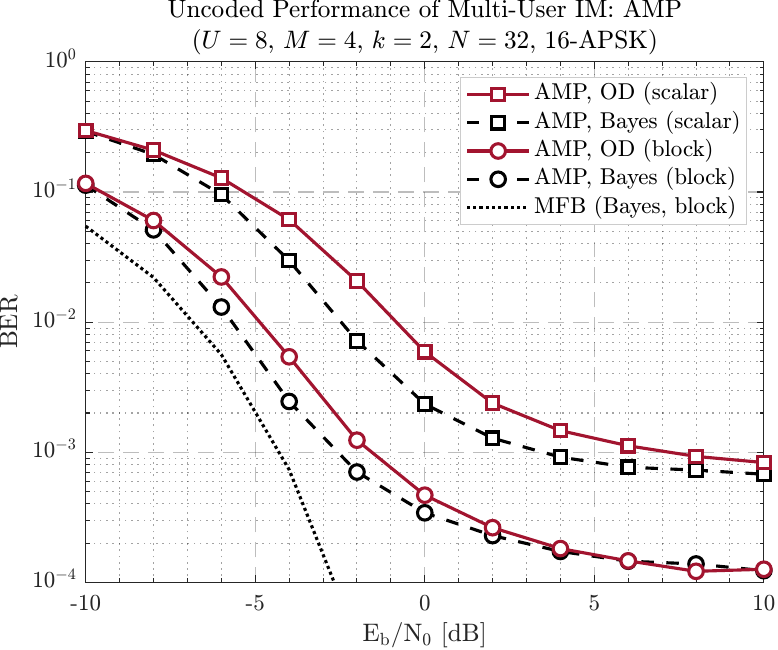}\label{fig:ber_large_a}}\hfill
\subfloat{\includegraphics[width=0.49\textwidth]{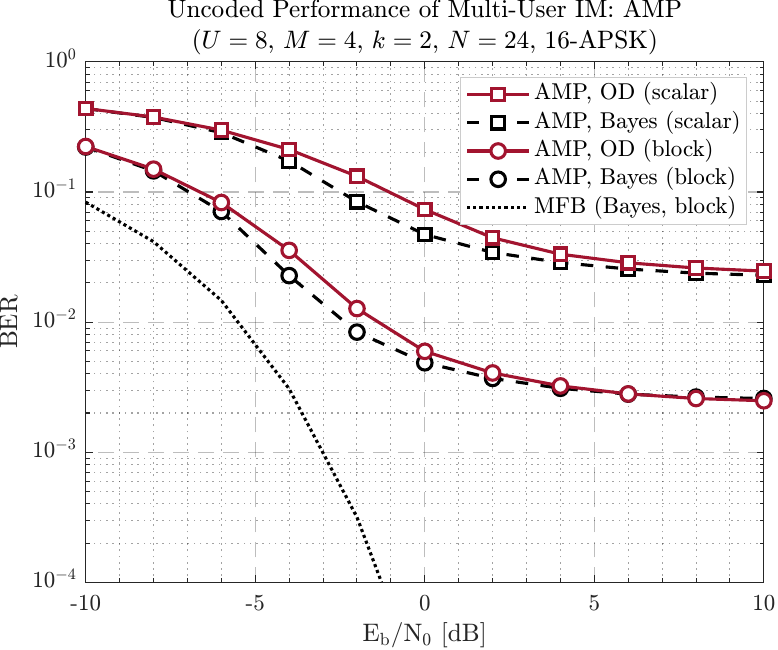}\label{fig:ber_large_b}}\\
\subfloat{\includegraphics[width=0.49\textwidth]{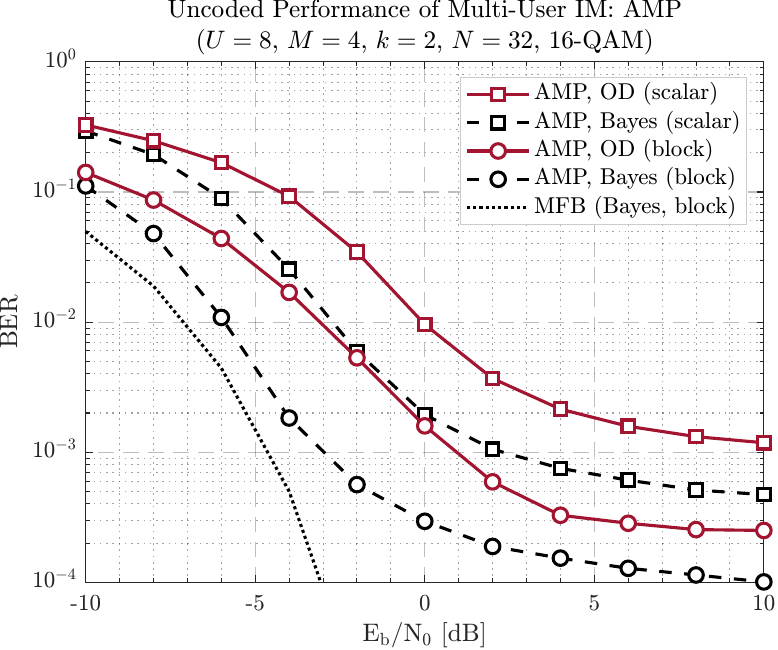}\label{fig:ber_large_c}}\hfill
\subfloat{\includegraphics[width=0.49\textwidth]{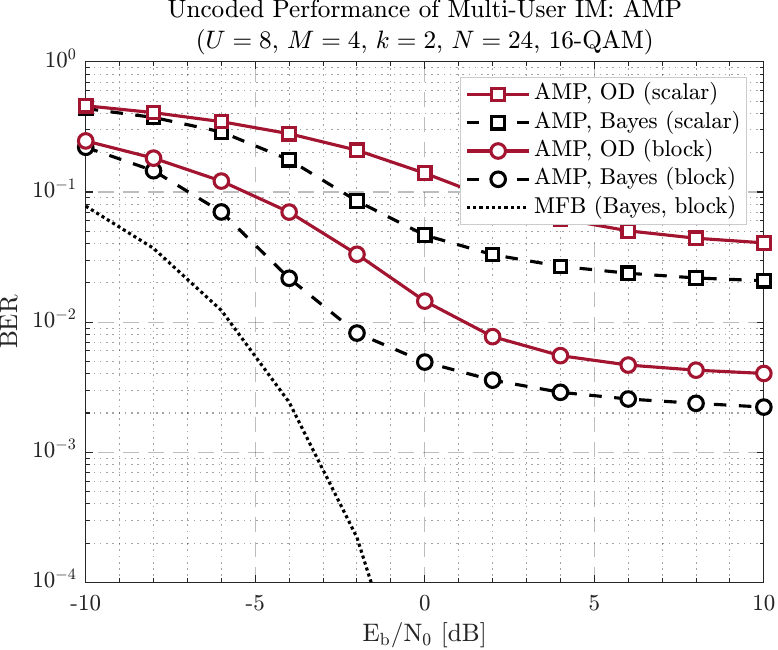}\label{fig:ber_large_d}}
\caption{\ac{BER} of \ac{AMP} with the \ac{IM} denoisers in a large system ($U=8$, $M=4$, $k=2$), with the \ac{MFB} as reference. Top: $16$-\ac{APSK}. Bottom: $16$-\ac{QAM}. Left: $N = 32$. Right: $N = 24$.}
\label{fig:ber_large}
\end{figure*}

\begin{figure}[t]
\centering
\includegraphics[width=\columnwidth]{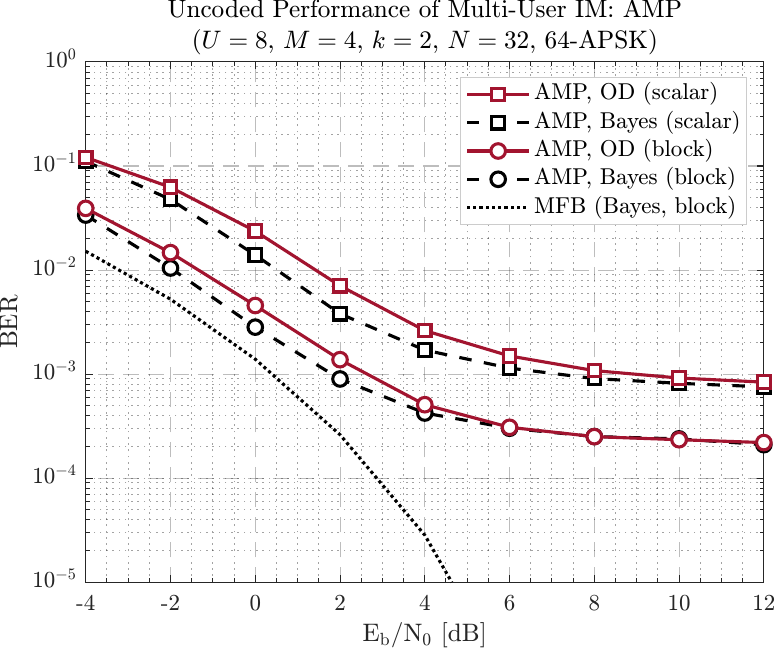}
\vspace{-2em}
\caption{\ac{BER} of \ac{AMP} with the \ac{IM} denoisers for $64$-\ac{APSK} ($U=8$, $M=4$, $k=2$, $N=32$), with the \ac{MFB} as reference.}
\label{fig:ber_apsk64}
\end{figure}

\section{Numerical Analysis}
\label{sec:results}

Unless stated otherwise, all results use the following setup.
Each user has $M = 4$ antennas, of which $k = 2$ are active ($\nu = 1/2$), with patterns from a balanced codebook of $Q = 4$ patterns, and symbols from the DVB-S2 $16$-\ac{APSK} constellation with code rate $8/9$, the Gray-labeled $16$-\ac{QAM} constellation or, in Section~\ref{sec:res_large}, the DVB-S2X $64$-\ac{APSK} constellation with code rate $4/5$.
The channel follows \ac{i.i.d.} Rayleigh fading as in \eqref{eqn:rx}, and \ac{AMP} operates on the column-normalized channel of Section~\ref{sec:se} with $50$ iterations, damping factor $0.5$ on both the estimate and the residual, and $\tau = \|\bm{z}\|^2/N$ estimated from the residual.
The \ac{SNR} is defined as $E_b/N_0$, where $E_b = kE_v/B$ is the energy per bit, and $B = \log_2 Q + k\log_2|\mathcal{X}|$ the number of bits per user and channel use.
The \ac{BER} counts both the index and the symbol bits, where the patterns are labeled in natural binary, and, for a wrongly detected pattern, the symbol bits are compared antenna by antenna.
In all figures, the Bayes and orbital denoisers are shown as black dashed and maroon solid lines, and the block and scalar variants with circles and squares, respectively.

\subsection{State Evolution}
\label{sec:res_se}
We first consider the denoisers alone.
Fig.~\ref{fig:mse_decoupled} shows their \ac{MSE} on the decoupled channel without interference, where $\tau = N_0$.
At low \ac{SNR}, the four denoisers perform similarly, since the phase can hardly be resolved at this noise level.
At high \ac{SNR}, the curves separate as predicted.
The \ac{MSE} of the Bayes denoisers decays exponentially, as in \eqref{eqn:mse_bayes}, whereas that of the orbital denoisers decays only linearly, as in \eqref{eqn:mse_od}.

We then consider the denoisers inside \ac{AMP}, with $U = 16$ users and $N = 128$ receive antennas ($\delta = 2$).
Fig.~\ref{fig:se} shows the normalized effective noise variance $\tau_t/\sigma^2$ over the iterations of undamped \ac{AMP} at $E_b/N_0 = 12$\,dB, where the \ac{SE} predictions closely match the simulated trajectories of both denoisers.
After most of the interference has been removed within the first few iterations, the two receivers settle at different levels.
The Bayes receiver becomes interference-free, with $\tau^\star = \sigma^2$, whereas the orbital receiver settles above, at $\tau^\star/\sigma^2 = 1/(1 - \nu/(2\delta)) = 1.143$, as predicted by \eqref{eqn:fp_od}.

\subsection{Small Systems}
\label{sec:res_small}
To compare with optimal detection, Fig.~\ref{fig:ber_small} considers $U = 2$ users with $16$-\ac{APSK} and $N = 8$ and $N = 16$ receive antennas, for which exhaustive \ac{ML} detection over all pairs of candidate vectors remains feasible.
As a further reference, we include vector \ac{GaBP} \cite{Rou_2022_Vgabp}.
Like the block denoisers, it treats the transmit vector of each user jointly.
Unlike \ac{AMP}, however, it evaluates each candidate vector directly against the received signal, and describes the interference from the other users with the full covariance of their estimates, rather than with the variances $\psi_m$ of the individual entries only.
It thereby captures the correlation between the entries of each user caused by the codebook, but has to evaluate all $Q|\mathcal{X}|^k$ candidate vectors explicitly.

All curves lie at low values of $E_b/N_0$, since $E_b$ is defined at the transmitter and each entry is received with an array gain of $N$.
In both configurations, the orbital and Bayes denoisers perform similarly, and the block denoisers outperform their scalar counterparts, since they exploit the codebook in every iteration.
At high \ac{SNR}, \ac{AMP} exhibits an error floor with all four denoisers.
This floor stems from the interference-cancellation stage of \ac{AMP}, whose matched filter is inaccurate at such small dimensions, rather than from the denoisers.
Replacing it by the \ac{LMMSE} stage of \ac{VAMP} \cite{Rangan_2017} or \ac{EP} \cite{Cespedes_2014} strongly reduces the floor for both types of denoisers, at a higher cost (not shown).
As more receive antennas become available, the floor decreases, and \ac{AMP} approaches the performance of \ac{ML} detection in the waterfall region.
For $N = 16$, the block orbital denoiser even attains a slightly lower floor than its Bayes counterpart, presumably because the Bayes denoisers are optimal only on the decoupled channel \eqref{eqn:decoupled}, which is inaccurate at these dimensions.

\subsection{Large Systems}
\label{sec:res_large}
Fig.~\ref{fig:ber_large} considers a larger system with $U = 8$ users, both $16$-\ac{APSK} and $16$-\ac{QAM}, and $N = 32$ and $N = 24$ receive antennas.
With $N = 24$, the receiver has fewer antennas than the $MU = 32$ transmit antennas, which makes the system underdetermined.
Detection nevertheless remains feasible, since only $kU = 16$ of the transmit antennas are active.

As a lower bound, we include the \ac{MFB}, denoted by a dotted line, for which the receiver is assumed to know the interference perfectly.
For each entry $m$, the contributions of all other entries are then subtracted from $\bm{y}$ exactly, and the remaining signal $\bm{h}_m v_m + \bm{n}$ is matched-filtered to $r_m = v_m + \bm{h}_m^{\mathrm{H}}\bm{n}/\|\bm{h}_m\|^2$, with noise variance $N_0/\|\bm{h}_m\|^2$, before the block Bayes denoiser is applied.
The \ac{MFB} thus shows the performance that would be achieved without any interference.

For $16$-\ac{APSK}, the orbital and Bayes denoisers perform similarly for both values of $N$, and the block denoisers again outperform the scalar ones.
At these loads, \eqref{eqn:fp_od} predicts a loss of $1.25$\,dB for $N = 32$ and $1.76$\,dB for $N = 24$ in the large-system limit.
At these finite dimensions, however, \ac{AMP} does not reach its \ac{SE} fixed point, and at high \ac{SNR} both types of denoisers run into the same error floor caused by the interference-cancellation stage of \ac{AMP}, which masks this difference.
For $16$-\ac{QAM}, in contrast, the orbital denoisers show a clear loss, while the error floor at high \ac{SNR} again stems from \ac{AMP} rather than from the denoisers.
This additional loss arises because a uniform phase approximates a ring well only if the ring carries many points \cite{Ranasinghe_2026OD}.
The rings of $16$-\ac{QAM} carry only four or eight points, whereas the outer ring of $16$-\ac{APSK} carries twelve, which makes \ac{APSK} better suited to orbital detection.
This trend continues for higher orders, as shown in Fig.~\ref{fig:ber_apsk64} for the DVB-S2X $64$-\ac{APSK} constellation with code rate $4/5$, whose rings carry $8$ to $20$ points.
Here, too, the orbital denoisers perform close to the Bayes denoisers.

\section{Complexity Analysis}
\label{sec:complexity}

\begin{table}[t]
\centering
\caption{Per-user complexity of the IM denoisers.}
\label{tab:complexity}
\begin{tabular}{lcc}
\hline
 & Bayes & Orbital \\
\hline
Scalar & $\mathcal{O}(M|\mathcal{X}|)$ & $\mathcal{O}(ML)$ \\
Block & $\mathcal{O}(M|\mathcal{X}| + Qk)$ & $\mathcal{O}(ML + Qk)$ \\
\hline
\end{tabular}
\end{table}

The denoiser is evaluated for every user in every iteration of the receiver.
Per entry and iteration, the interference cancellation of \ac{AMP} requires $\mathcal{O}(N)$ operations for its two matrix-vector products, whereas the Bayes denoisers require $\mathcal{O}(|\mathcal{X}|)$ exponentials, such that the denoiser dominates the overall cost for high-order constellations.
We now compare this cost for the four denoisers, first analytically and then by measured run times.
In all cases, it is dominated by the per-entry quantities and, for the block denoisers, by the pattern posterior, as summarized in Table~\ref{tab:complexity}.

The Bayes denoisers evaluate, for each of the $M$ entries, one exponential per constellation point in \eqref{eqn:evidence_exact}--\eqref{eqn:cond_exact}, at a cost of $\mathcal{O}(M|\mathcal{X}|)$.
The orbital denoisers evaluate, for each entry, one term per ring in \eqref{eqn:evidence}--\eqref{eqn:cond_od}, at a cost of $\mathcal{O}(ML)$.
Although each of these terms involves the Bessel functions $I_0$ and $I_1$, which are more costly than an exponential by a constant factor, this overhead can be reduced by tabulating $\ln I_0$ and $\vartheta$ offline.
In our implementation, $I_0$ and $I_1$ are evaluated in the scaled form $e^{-\kappa}I_n(\kappa)$, which avoids overflow at large $\kappa$.
The block denoisers additionally evaluate the pattern posterior, a sum over $Q$ patterns of products of $k$ evidences, at a cost of $\mathcal{O}(Qk)$.
This cost is common to both types of denoisers, and avoids the $\mathcal{O}(Q|\mathcal{X}|^k)$ cost of a direct evaluation of \eqref{eqn:posterior_mean}.

Per entry, the Bayes denoisers thus evaluate $|\mathcal{X}|$ terms, whereas the orbital denoisers evaluate only $L$, that is, $|\mathcal{X}|/L$ times fewer, which corresponds to the average number of points per ring.
For the \ac{APSK} constellations of the DVB-S2 and DVB-S2X standards, the number of rings grows much more slowly than the constellation size, from $L = 2$ for $16$-\ac{APSK} to $L = 8$ for $256$-\ac{APSK}.
The ratio $|\mathcal{X}|/L$ therefore grows from $8$ to $32$, and with it the reduction in the number of terms evaluated by the orbital denoisers.

\begin{figure}[!t]
\centering
\includegraphics[width=\columnwidth]{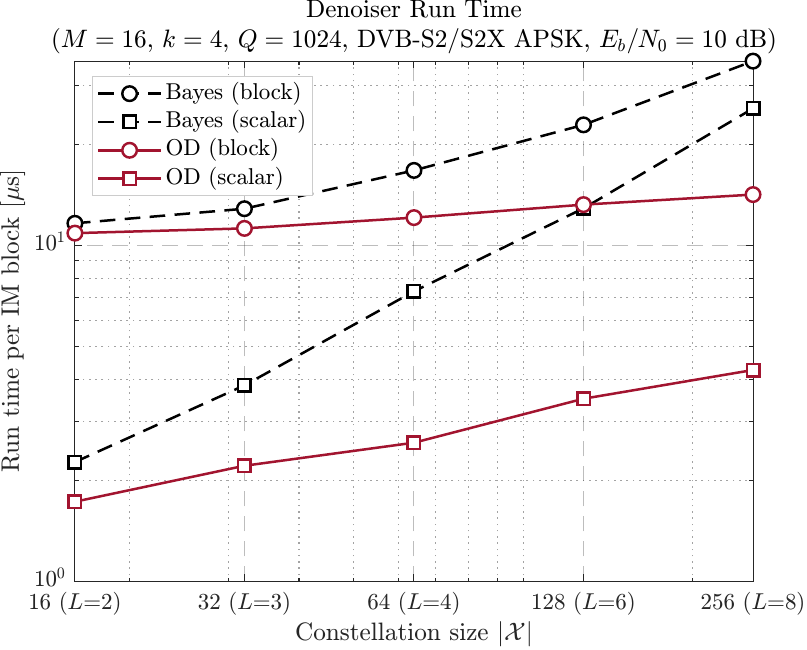}
\vspace{-2em}
\caption{Run time per block of the \ac{IM} denoisers for DVB-S2/S2X \ac{APSK} constellations ($M=16$, $k=4$, $Q=1024$).}
\label{fig:runtime}
\end{figure}

To verify this analysis, Fig.~\ref{fig:runtime} shows the measured run time per \ac{IM} block of the four denoisers for the \ac{APSK} constellations of the DVB-S2 and DVB-S2X standards.\footnote{Measured in MATLAB R2023b on an Intel Core Ultra 9 285K CPU at 3.7\,GHz with 128\,GB RAM, as the median run time of \texttt{timeit} over $10^4$ jointly processed blocks, excluding the hard decisions.}
To make the cost of the pattern posterior visible, we consider a larger codebook than in Section~\ref{sec:results}, with $M = 16$, $k = 4$ and $Q = 1024$.
As expected, the run time of the Bayes denoisers grows rapidly with the constellation order, whereas that of the orbital denoisers grows only slowly.
Despite the Bessel functions in each term, the orbital denoisers are therefore faster than their Bayes counterparts for all considered constellations, and their gain increases with the constellation order.
The block denoisers, in turn, are slower than the scalar ones by a nearly constant offset, which corresponds to the $\mathcal{O}(Qk)$ cost of the pattern posterior and does not depend on the constellation.
For the Bayes denoisers, this offset is soon outweighed by the per-entry cost, whereas for the orbital denoisers, whose per-entry cost is small, it dominates the run time.
For the even larger codebooks of massive and multi-dimensional \ac{IM}, the pattern posterior therefore becomes the main cost of the orbital denoisers.

\section{Conclusion}
\label{sec:conclusion}
Bayes-optimal denoisers for multi-user \ac{IM} evaluate every point of the constellation for every antenna, such that their cost grows with the constellation size.
In this paper, we reduced this cost by orbital detection, which fits \ac{IM} naturally, since an inactive antenna corresponds to a ring of radius zero.
To this end, we replaced the discrete prior of the transmit vector by its maximum-entropy relaxation, which keeps the patterns, the zeros and the rings exactly, and treats the phase on each ring as uniform.
From this relaxed prior, we derived a scalar and a block orbital denoiser in closed form, the latter exploiting the activation codebook.
With a uniform phase, all points of a ring can be treated together, such that both denoisers evaluate one term per ring instead of one per constellation point, and their complexity grows with the number of rings rather than with the constellation size.

The \ac{SE} analysis showed that the relaxation comes at a cost.
Since the phase of an active entry is never resolved, the noise along the ring remains, such that the \ac{MSE} of the orbital denoisers decreases only linearly with the noise variance, rather than exponentially as for the Bayes-optimal denoisers.
Inside \ac{AMP}, this remaining error raises the fixed point by the factor $1/(1-\nu/(2\delta))$, which depends only on the activation ratio and the load, as confirmed by simulations.
The \ac{BER} results further showed that the orbital denoisers are best suited to \ac{APSK}, whose rings carry many points and are thus well approximated by a uniform phase.
With \ac{APSK}, they perform close to the Bayes-optimal denoisers at a lower run time, whereas with \ac{QAM}, whose rings carry only a few points, they lose performance.
Orbital detection is therefore well suited to \ac{IM} with high-order \ac{APSK}, where it lowers the complexity at a small loss in performance, as long as the system is not heavily loaded.
Since the constellations of DVB-S2X are used together with channel codes, extending the orbital denoisers to soft bit outputs for a channel decoder remains an open problem.

Beyond the setting considered here, the proposed orbital priors depend on the activation codebook only through the set of patterns $\mathcal{Q}$ and therefore extend directly to the large codebooks of multi-dimensional and variable-weight \ac{IM}, in which several resource domains, such as space, frequency and time, are indexed jointly.
For such codebooks, the number of patterns grows combinatorially, and, with the constellation handled by \ac{OD}, the codebook becomes the main source of complexity.
Quantum search methods, such as Grover adaptive search \cite{Gilliam_2021}, have already been applied to the detection and codebook design of \ac{IM} \cite{Ishikawa_2021_IM, Yukiyoshi_2024, Rou_Asilomar2024}, and address exactly this part of the problem.
Combining orbital denoisers, which reduce the cost per resource, with quantum search over large codebooks is therefore a promising direction for future work.

\section*{Acknowledgment}
This work was supported by the Deutsche Forschungsgemeinschaft (DFG, German Research Foundation) under the project QUBYSM, grant number 576171458.

\bibliographystyle{IEEEtran}
\bibliography{references}

@article{Saad_2020,
  author  = {Saad, Walid and Bennis, Mehdi and Chen, Mingzhe},
  title   = {A Vision of {6G} Wireless Systems: Applications, Trends, Technologies, and Open Research Problems},
  journal = {IEEE Netw.},
  volume  = {34},
  number  = {3},
  pages   = {134--142},
  year    = {2020},
  doi     = {10.1109/MNET.001.1900287}
}

@article{Rappaport_2019,
  author  = {Rappaport, Theodore S. and Xing, Yunchou and Kanhere, Ojas and Ju, Shihao and Madanayake, Arjuna and Mandal, Soumyajit and Alkhateeb, Ahmed and Trichopoulos, Georgios C.},
  title   = {Wireless Communications and Applications Above 100 {GHz}: Opportunities and Challenges for {6G} and Beyond},
  journal = {IEEE Access},
  volume  = {7},
  pages   = {78729--78757},
  year    = {2019},
  doi     = {10.1109/ACCESS.2019.2921522}
}

@article{Uusitalo_2021,
  author  = {Uusitalo, Mikko A. and Rugeland, Patrik and Boldi, Mauro Renato and Strinati, Emilio Calvanese and Demestichas, Panagiotis and Ericson, M{\aa}rten and Fettweis, Gerhard P. and Filippou, Miltiadis C. and Gati, Azeddine and Hamon, Marie-Helene and Hoffmann, Marco and Latva-Aho, Matti and P{\"a}rssinen, Aarno and Richerzhagen, Bj{\"o}rn and Schotten, Hans and Svensson, Tommy and Wikstr{\"o}m, Gustav and Wymeersch, Henk and Ziegler, Volker and Zou, Yaning},
  title   = {{6G} Vision, Value, Use Cases and Technologies From {European} {6G} Flagship Project {Hexa-X}},
  journal = {IEEE Access},
  volume  = {9},
  pages   = {160004--160020},
  year    = {2021},
  doi     = {10.1109/ACCESS.2021.3130030}
}

@article{Tataria_2021,
  author  = {Tataria, Harsh and Shafi, Mansoor and Molisch, Andreas F. and Dohler, Mischa and Sj{\"o}land, Henrik and Tufvesson, Fredrik},
  title   = {{6G} Wireless Systems: Vision, Requirements, Challenges, Insights, and Opportunities},
  journal = {Proc. IEEE},
  volume  = {109},
  number  = {7},
  pages   = {1166--1199},
  year    = {2021},
  doi     = {10.1109/JPROC.2021.3061701}
}

@article{Huo_2023,
  author  = {Huo, Yiming and Lin, Xingqin and Di, Boya and Zhang, Hongliang and Hernando, Francisco Javier Lorca and Tan, Ahmet Serdar and Mumtaz, Shahid and Demir, {\"O}zlem Tu{\u{g}}fe and Chen-Hu, Kun},
  title   = {Technology Trends for Massive {MIMO} Towards {6G}},
  journal = {Sensors},
  volume  = {23},
  number  = {13},
  pages   = {6062},
  year    = {2023},
  doi     = {10.3390/s23136062}
}

@article{Larsson_2014,
  author  = {Larsson, Erik G. and Edfors, Ove and Tufvesson, Fredrik and Marzetta, Thomas L.},
  title   = {Massive {MIMO} for Next Generation Wireless Systems},
  journal = {IEEE Commun. Mag.},
  volume  = {52},
  number  = {2},
  pages   = {186--195},
  year    = {2014},
  doi     = {10.1109/MCOM.2014.6736761}
}

@incollection{Tripathi_2021,
  author    = {Tripathi, Shuchi and Sabu, Nithin V. and Gupta, Abhishek K. and Dhillon, Harpreet S.},
  title     = {Millimeter-Wave and Terahertz Spectrum for {6G} Wireless},
  booktitle = {{6G} Mobile Wireless Networks},
  editor    = {Wu, Yulei and Singh, Sukhdeep and Taleb, Tarik and Roy, Abhishek and Dhillon, Harpreet S. and Kanagarathinam, Madhan Raj and De, Aloknath},
  publisher = {Springer},
  address   = {Cham, Switzerland},
  pages     = {83--121},
  year      = {2021},
  doi       = {10.1007/978-3-030-72777-2_6}
}

@article{Song_2022,
  author  = {Song, Ho-Jin and Lee, Namyoon},
  title   = {Terahertz Communications: Challenges in the Next Decade},
  journal = {IEEE Trans. THz Sci. Technol.},
  volume  = {12},
  number  = {2},
  pages   = {105--117},
  year    = {2022},
  doi     = {10.1109/TTHZ.2021.3128677}
}

@article{Basar_2016,
  author  = {Basar, Ertugrul},
  title   = {Index Modulation Techniques for {5G} Wireless Networks},
  journal = {IEEE Commun. Mag.},
  volume  = {54},
  number  = {7},
  pages   = {168--175},
  year    = {2016},
  doi     = {10.1109/MCOM.2016.7509396}
}

@article{Mao_2019,
  author  = {Mao, Tianqi and Wang, Qi and Wang, Zhaocheng and Chen, Sheng},
  title   = {Novel Index Modulation Techniques: A Survey},
  journal = {IEEE Commun. Surveys Tuts.},
  volume  = {21},
  number  = {1},
  pages   = {315--348},
  year    = {2019},
  doi     = {10.1109/COMST.2018.2858567}
}

@article{Ishikawa_2018,
  author  = {Ishikawa, Naoki and Sugiura, Shinya and Hanzo, Lajos},
  title   = {50 Years of Permutation, Spatial and Index Modulation: From Classic {RF} to Visible Light Communications and Data Storage},
  journal = {IEEE Commun. Surveys Tuts.},
  volume  = {20},
  number  = {3},
  pages   = {1905--1938},
  year    = {2018},
  doi     = {10.1109/COMST.2018.2815642}
}

@article{Cheng_2018,
  author  = {Cheng, Xiang and Zhang, Meng and Wen, Miaowen and Yang, Liuqing},
  title   = {Index Modulation for {5G}: Striving to Do More With Less},
  journal = {IEEE Wireless Commun.},
  volume  = {25},
  number  = {2},
  pages   = {126--132},
  year    = {2018},
  doi     = {10.1109/MWC.2018.1600355}
}

@article{Shamasundar_2022,
  author  = {Shamasundar, Bharath and Nosratinia, Aria},
  title   = {On the Capacity of Index Modulation},
  journal = {IEEE Trans. Wireless Commun.},
  volume  = {21},
  number  = {11},
  pages   = {9114--9126},
  year    = {2022},
  doi     = {10.1109/TWC.2022.3173207}
}

@article{Sugiura_2017,
  author  = {Sugiura, Shinya and Ishihara, Takumi and Nakao, Miyu},
  title   = {State-of-the-Art Design of Index Modulation in the Space, Time, and Frequency Domains: Benefits and Fundamental Limitations},
  journal = {IEEE Access},
  volume  = {5},
  pages   = {21774--21790},
  year    = {2017},
  doi     = {10.1109/ACCESS.2017.2763978}
}

@article{Wen_2016,
  author  = {Wen, Miaowen and Cheng, Xiang and Ma, Meng and Jiao, Bingli and Poor, H. Vincent},
  title   = {On the Achievable Rate of {OFDM} With Index Modulation},
  journal = {IEEE Trans. Signal Process.},
  volume  = {64},
  number  = {8},
  pages   = {1919--1932},
  year    = {2016},
  doi     = {10.1109/TSP.2015.2500880}
}

@article{Wen_2017,
  author  = {Wen, Miaowen and Basar, Ertugrul and Li, Qiang and Zheng, Beixiong and Zhang, Meng},
  title   = {Multiple-Mode Orthogonal Frequency Division Multiplexing With Index Modulation},
  journal = {IEEE Trans. Commun.},
  volume  = {65},
  number  = {9},
  pages   = {3892--3906},
  year    = {2017},
  doi     = {10.1109/TCOMM.2017.2710312}
}

@article{Li_2020,
  author  = {Li, Qiang and Wen, Miaowen and Clerckx, Bruno and Mumtaz, Shahid and Al-Dulaimi, Anwer and Hu, Rose Qingyang},
  title   = {Subcarrier Index Modulation for Future Wireless Networks: Principles, Applications, and Challenges},
  journal = {IEEE Wireless Commun.},
  volume  = {27},
  number  = {3},
  pages   = {118--125},
  year    = {2020},
  doi     = {10.1109/MWC.001.1900335}
}

@article{Wen_2019,
  author  = {Wen, Miaowen and Zheng, Beixiong and Kim, Kyeong Jin and Di Renzo, Marco and Tsiftsis, Theodoros A. and Chen, Kwang-Cheng and Al-Dhahir, Naofal},
  title   = {A Survey on Spatial Modulation in Emerging Wireless Systems: Research Progresses and Applications},
  journal = {IEEE J. Sel. Areas Commun.},
  volume  = {37},
  number  = {9},
  pages   = {1949--1972},
  year    = {2019},
  doi     = {10.1109/JSAC.2019.2929453}
}

@inproceedings{Mesleh_2006,
  author    = {Mesleh, Raed and Haas, Harald and Ahn, Chang Wook and Yun, Sangboh},
  title     = {Spatial Modulation -- {A} New Low Complexity Spectral Efficiency Enhancing Technique},
  booktitle = {Proc. 1st Int. Conf. Commun. Netw. China (ChinaCom)},
  pages     = {1--5},
  year      = {2006},
  doi       = {10.1109/CHINACOM.2006.344658}
}

@inproceedings{Younis_2010,
  author    = {Younis, Abdelhamid and Serafimovski, Nikola and Mesleh, Raed and Haas, Harald},
  title     = {Generalised Spatial Modulation},
  booktitle = {Proc. 44th Asilomar Conf. Signals, Syst., Comput.},
  pages     = {1498--1502},
  year      = {2010},
  doi       = {10.1109/ACSSC.2010.5757786}
}

@article{Rou_TWC_IM2025,
  author  = {Rou, Hyeon Seok and de Abreu, Giuseppe Thadeu Freitas and Takahashi, Takumi and Gonz{\'a}lez G., David and Gonsa, Osvaldo},
  title   = {Enabling Massive Index Modulation Systems via Combinatorics-Free Detection},
  journal = {IEEE Trans. Wireless Commun.},
  volume  = {24},
  number  = {9},
  pages   = {8025--8039},
  year    = {2025},
  doi     = {10.1109/TWC.2025.3564159}
}

@inproceedings{Rou_Asilomar2024,
  author    = {Rou, Hyeon Seok and Yukiyoshi, Kein and Mikuriya, Taku and de Abreu, Giuseppe Thadeu Freitas and Ishikawa, Naoki},
  title     = {{AFDM} Chirp-Permutation-Index Modulation With Quantum-Accelerated Codebook Design},
  booktitle = {Proc. 58th Asilomar Conf. Signals, Syst., Comput.},
  pages     = {817--821},
  year      = {2024},
  doi       = {10.1109/IEEECONF60004.2024.10943004}
}

@article{Rou_QSPM_TWC2022,
  author  = {Rou, Hyeon Seok and de Abreu, Giuseppe Thadeu Freitas and Iimori, Hiroki and Gonz{\'a}lez G., David and Gonsa, Osvaldo},
  title   = {Scalable Quadrature Spatial Modulation},
  journal = {IEEE Trans. Wireless Commun.},
  volume  = {21},
  number  = {11},
  pages   = {9293--9311},
  year    = {2022},
  doi     = {10.1109/TWC.2022.3175579}
}

@inproceedings{Rou_2022_Vgabp,
  author    = {Rou, Hyeon Seok and de Abreu, Giuseppe Thadeu Freitas and Takahashi, Takumi},
  title     = {An Efficient Vector-Valued Belief Propagation Decoder for Quadrature Spatial Modulation},
  booktitle = {Proc. 56th Asilomar Conf. Signals, Syst., Comput.},
  pages     = {27--31},
  year      = {2022},
  doi       = {10.1109/IEEECONF56349.2022.10051822}
}

@article{Shengchu_2015,
  author  = {Wang, Shengchu and Li, Yunzhou and Zhao, Ming and Wang, Jing},
  title   = {Energy-Efficient and Low-Complexity Uplink Transceiver for Massive Spatial Modulation {MIMO}},
  journal = {IEEE Trans. Veh. Technol.},
  volume  = {64},
  number  = {10},
  pages   = {4617--4632},
  year    = {2015},
  doi     = {10.1109/TVT.2014.2373364}
}

@article{Shengchu_2015_ADC,
  author  = {Wang, Shengchu and Li, Yunzhou and Wang, Jing},
  title   = {Multiuser Detection in Massive Spatial Modulation {MIMO} With Low-Resolution {ADCs}},
  journal = {IEEE Trans. Wireless Commun.},
  volume  = {14},
  number  = {4},
  pages   = {2156--2168},
  year    = {2015},
  doi     = {10.1109/TWC.2014.2382098}
}

@article{Sui_2021,
  author  = {Sui, Zeping and Yan, Shefeng and Zhang, Hongming and Yang, Lie-Liang and Hanzo, Lajos},
  title   = {Approximate Message Passing Algorithms for Low Complexity {OFDM-IM} Detection},
  journal = {IEEE Trans. Veh. Technol.},
  volume  = {70},
  number  = {9},
  pages   = {9607--9612},
  year    = {2021},
  doi     = {10.1109/TVT.2021.3101894}
}

@article{Meng_2016,
  author  = {Meng, Xiangming and Wu, Sheng and Kuang, Linling and Huang, Defeng and Lu, Jianhua},
  title   = {Multi-User Detection for Spatial Modulation via Structured Approximate Message Passing},
  journal = {IEEE Commun. Lett.},
  volume  = {20},
  number  = {8},
  pages   = {1527--1530},
  year    = {2016},
  doi     = {10.1109/LCOMM.2016.2577627}
}

@article{Wei_2019,
  author  = {Wei, Li and Zheng, Jianping and Liu, Qin},
  title   = {Approximate Message Passing Detector for Index Modulation With Multiple Active Resources},
  journal = {IEEE Trans. Veh. Technol.},
  volume  = {68},
  number  = {1},
  pages   = {972--976},
  year    = {2019},
  doi     = {10.1109/TVT.2018.2879976}
}

@article{Elbir_2024,
  author  = {Elbir, Ahmet M. and Celik, Abdulkadir and Eltawil, Ahmed M. and Amin, Moeness G.},
  title   = {Index Modulation for Integrated Sensing and Communications: A Signal Processing Perspective},
  journal = {IEEE Signal Process. Mag.},
  volume  = {41},
  number  = {5},
  pages   = {44--55},
  year    = {2024},
  doi     = {10.1109/MSP.2024.3444195}
}

@article{Ma_2021,
  author  = {Ma, Dingyou and Shlezinger, Nir and Huang, Tianyao and Shavit, Yariv and Namer, Moshe and Liu, Yimin and Eldar, Yonina C.},
  title   = {Spatial Modulation for Joint Radar-Communications Systems: Design, Analysis, and Hardware Prototype},
  journal = {IEEE Trans. Veh. Technol.},
  volume  = {70},
  number  = {3},
  pages   = {2283--2298},
  year    = {2021},
  doi     = {10.1109/TVT.2021.3056408}
}

@inproceedings{Mai_2023,
  author    = {El Mai, Aya and Rou, Hyeon Seok and de Abreu, Giuseppe Thadeu Freitas},
  title     = {Efficient Joint Radar and Communication Exploiting Sparsity and Spatial Modulation},
  booktitle = {Proc. IEEE 9th Int. Workshop Comput. Adv. Multi-Sensor Adapt. Process. (CAMSAP)},
  pages     = {236--240},
  year      = {2023},
  doi       = {10.1109/CAMSAP58249.2023.10403429}
}

@article{Li_2023,
  author  = {Li, Jun and Dang, Shuping and Wen, Miaowen and Li, Qiang and Chen, Yingyang and Huang, Yu and Shang, Wenli},
  title   = {Index Modulation Multiple Access for {6G} Communications: Principles, Applications, and Challenges},
  journal = {IEEE Netw.},
  volume  = {37},
  number  = {1},
  pages   = {52--60},
  year    = {2023},
  doi     = {10.1109/MNET.002.2200433}
}

@article{Lakshmi_2015,
  author  = {Lakshmi Narasimhan, T. and Raviteja, P. and Chockalingam, A.},
  title   = {Generalized Spatial Modulation in Large-Scale Multiuser {MIMO} Systems},
  journal = {IEEE Trans. Wireless Commun.},
  volume  = {14},
  number  = {7},
  pages   = {3764--3779},
  year    = {2015},
  doi     = {10.1109/TWC.2015.2411651}
}

@article{Nguyen_2018,
  author  = {Nguyen, Thang Van Hong and Sugiura, Shinya and Lee, Kyungchun},
  title   = {Low-Complexity Sphere Search-Based Adaptive Spatial Modulation},
  journal = {IEEE Trans. Veh. Technol.},
  volume  = {67},
  number  = {8},
  pages   = {7836--7840},
  year    = {2018},
  doi     = {10.1109/TVT.2018.2836669}
}

@article{Canlin_2022,
  author  = {Li, Canlin and Wang, Lei and Nie, Gaoyang},
  title   = {Quadrature Spatial Modulation With the Fourth Order Transmit Diversity and Low-Complexity Sphere Decoding for Large-Scale {MIMO} Systems},
  journal = {IEEE Trans. Veh. Technol.},
  volume  = {71},
  number  = {8},
  pages   = {8603--8614},
  year    = {2022},
  doi     = {10.1109/TVT.2022.3173808}
}

@article{Xiao_2019,
  author  = {Xiao, Lixia and Xiao, Pei and Xiao, Yue and Haas, Harald and Mohamed, Abdelrahim and Hanzo, Lajos},
  title   = {Compressive Sensing Assisted Generalized Quadrature Spatial Modulation for Massive {MIMO} Systems},
  journal = {IEEE Trans. Commun.},
  volume  = {67},
  number  = {7},
  pages   = {4795--4810},
  year    = {2019},
  doi     = {10.1109/TCOMM.2019.2909017}
}

@article{Xiao_2017,
  author  = {Xiao, Lixia and Yang, Ping and Xiao, Yue and Fan, Shiwen and Di Renzo, Marco and Xiang, Wei and Li, Shaoqian},
  title   = {Efficient Compressive Sensing Detectors for Generalized Spatial Modulation Systems},
  journal = {IEEE Trans. Veh. Technol.},
  volume  = {66},
  number  = {2},
  pages   = {1284--1298},
  year    = {2017},
  doi     = {10.1109/TVT.2016.2558205}
}

@article{An_2022,
  author  = {An, Jiancheng and Xu, Chao and Liu, Yusha and Gan, Lu and Hanzo, Lajos},
  title   = {The Achievable Rate Analysis of Generalized Quadrature Spatial Modulation and a Pair of Low-Complexity Detectors},
  journal = {IEEE Trans. Veh. Technol.},
  volume  = {71},
  number  = {5},
  pages   = {5203--5215},
  year    = {2022},
  doi     = {10.1109/TVT.2022.3155244}
}

@article{Zhang_2026,
  author  = {Zhang, Di and Cui, Yuanhao and Cao, Xiaowen and Su, Nanchi and Gong, Yi and Liu, Fan and Yuan, Weijie and Jing, Xiaojun and Zhang, J. Andrew and Xu, Jie and Masouros, Christos and Niyato, Dusit and Di Renzo, Marco},
  title   = {Integrated Sensing and Communications Over the Years: An Evolution Perspective},
  journal = {IEEE Commun. Surveys Tuts.},
  volume  = {28},
  pages   = {5014--5048},
  year    = {2026},
  doi     = {10.1109/COMST.2026.3655674}
}

@article{Wild_2021,
  author  = {Wild, Thorsten and Braun, Volker and Viswanathan, Harish},
  title   = {Joint Design of Communication and Sensing for Beyond {5G} and {6G} Systems},
  journal = {IEEE Access},
  volume  = {9},
  pages   = {30845--30857},
  year    = {2021},
  doi     = {10.1109/ACCESS.2021.3059488}
}

@article{Liu_2022,
  author  = {Liu, Fan and Cui, Yuanhao and Masouros, Christos and Xu, Jie and Han, Tony Xiao and Eldar, Yonina C. and Buzzi, Stefano},
  title   = {Integrated Sensing and Communications: Toward Dual-Functional Wireless Networks for {6G} and Beyond},
  journal = {IEEE J. Sel. Areas Commun.},
  volume  = {40},
  number  = {6},
  pages   = {1728--1767},
  year    = {2022},
  doi     = {10.1109/JSAC.2022.3156632}
}

@article{Wang_2022,
  author  = {Wang, Jian and Varshney, Neeraj and Gentile, Camillo and Blandino, Steve and Chuang, Jack and Golmie, Nada},
  title   = {Integrated Sensing and Communication: Enabling Techniques, Applications, Tools and Data Sets, Standardization, and Future Directions},
  journal = {IEEE Internet Things J.},
  volume  = {9},
  number  = {23},
  pages   = {23416--23440},
  year    = {2022},
  doi     = {10.1109/JIOT.2022.3190845}
}

@article{Ando_ITJ2025,
  author  = {Ando, Kengo and Sato, Koya and de Abreu, Giuseppe Thadeu Freitas and Gonz{\'a}lez G., David and Gonsa, Osvaldo},
  title   = {{Bayesian} Optimization Aided Low-Complexity Beamforming Design for Over-the-Air Computing},
  journal = {IEEE Internet Things J.},
  volume  = {12},
  number  = {14},
  pages   = {28177--28189},
  year    = {2025},
  doi     = {10.1109/JIOT.2025.3565855}
}

@inproceedings{Rou_ICASSP2026,
  author    = {Rou, Hyeon Seok and Ando, Kengo and de Abreu, Giuseppe Thadeu Freitas and Gonz{\'a}lez G., David},
  title     = {Quadrature Over-the-Air-Computing for Multimodal Dual-Stream Signal Processing},
  booktitle = {Proc. IEEE Int. Conf. Acoust., Speech, Signal Process. (ICASSP)},
  pages     = {21376--21380},
  year      = {2026},
  doi       = {10.1109/ICASSP55912.2026.11465041}
}

@article{Wang_2024,
  author  = {Wang, Zhibin and Zhao, Yapeng and Zhou, Yong and Shi, Yuanming and Jiang, Chunxiao and Letaief, Khaled B.},
  title   = {Over-the-Air Computation for {6G}: Foundations, Technologies, and Applications},
  journal = {IEEE Internet Things J.},
  volume  = {11},
  number  = {14},
  pages   = {24634--24658},
  year    = {2024},
  doi     = {10.1109/JIOT.2024.3405448}
}

@article{Liu_2020,
  author  = {Liu, Wanchun and Zang, Xin and Li, Yonghui and Vucetic, Branka},
  title   = {Over-the-Air Computation Systems: Optimization, Analysis and Scaling Laws},
  journal = {IEEE Trans. Wireless Commun.},
  volume  = {19},
  number  = {8},
  pages   = {5488--5502},
  year    = {2020},
  doi     = {10.1109/TWC.2020.2993703}
}

@article{Nazer_2007,
  author  = {Nazer, Bobak and Gastpar, Michael},
  title   = {Computation Over Multiple-Access Channels},
  journal = {IEEE Trans. Inf. Theory},
  volume  = {53},
  number  = {10},
  pages   = {3498--3516},
  year    = {2007},
  doi     = {10.1109/TIT.2007.904785}
}

@article{Fuhrling_2025_Ego,
  author  = {F{\"u}hrling, Niclas and de Abreu, Giuseppe Thadeu Freitas and Gonz{\'a}lez G., David and Gonsa, Osvaldo},
  title   = {Robust Egoistic Rigid Body Localization},
  journal = {IEEE Trans. Signal Process.},
  volume  = {73},
  pages   = {5076--5089},
  year    = {2025},
  doi     = {10.1109/TSP.2025.3637317}
}

@article{Obeidat_2021,
  author  = {Obeidat, Huthaifa and Shuaieb, Wafa and Obeidat, Omar and Abd-Alhameed, Raed},
  title   = {A Review of Indoor Localization Techniques and Wireless Technologies},
  journal = {Wireless Pers. Commun.},
  volume  = {119},
  number  = {1},
  pages   = {289--327},
  year    = {2021},
  doi     = {10.1007/s11277-021-08209-5}
}

@article{Fuhrling_2025_6D,
  author  = {F{\"u}hrling, Niclas and Vizitiv, Volodymyr and Ranasinghe, Kuranage Roche Rayan and Rou, Hyeon Seok and de Abreu, Giuseppe Thadeu Freitas and Gonz{\'a}lez G., David and Gonsa, Osvaldo},
  title   = {{6D} Rigid Body Localization and Velocity Estimation via {Gaussian} Belief Propagation},
  journal = {IEEE Trans. Signal Process.},
  volume  = {73},
  pages   = {3902--3917},
  year    = {2025},
  doi     = {10.1109/TSP.2025.3614284}
}

@article{Gustafsson_2005,
  author  = {Gustafsson, Fredrik and Gunnarsson, Fredrik},
  title   = {Mobile Positioning Using Wireless Networks: Possibilities and Fundamental Limitations Based on Available Wireless Network Measurements},
  journal = {IEEE Signal Process. Mag.},
  volume  = {22},
  number  = {4},
  pages   = {41--53},
  year    = {2005},
  doi     = {10.1109/MSP.2005.1458284}
}

@inproceedings{Donoho_2010_AMPCS1,
  author    = {Donoho, David L. and Maleki, Arian and Montanari, Andrea},
  title     = {Message Passing Algorithms for Compressed Sensing: {I}. {Motivation} and Construction},
  booktitle = {Proc. IEEE Inf. Theory Workshop (ITW)},
  pages     = {1--5},
  year      = {2010},
  doi       = {10.1109/ITWKSPS.2010.5503193}
}

@inproceedings{Donoho_2010_AMPCS2,
  author    = {Donoho, David L. and Maleki, Arian and Montanari, Andrea},
  title     = {Message Passing Algorithms for Compressed Sensing: {II}. {Analysis} and Validation},
  booktitle = {Proc. IEEE Inf. Theory Workshop (ITW)},
  pages     = {1--5},
  year      = {2010},
  doi       = {10.1109/ITWKSPS.2010.5503228}
}

@article{Bayati_2011,
  author  = {Bayati, Mohsen and Montanari, Andrea},
  title   = {The Dynamics of Message Passing on Dense Graphs, With Applications to Compressed Sensing},
  journal = {IEEE Trans. Inf. Theory},
  volume  = {57},
  number  = {2},
  pages   = {764--785},
  year    = {2011},
  doi     = {10.1109/TIT.2010.2094817}
}

@inproceedings{Maleki_2010,
  author    = {Maleki, Arian and Montanari, Andrea},
  title     = {Analysis of Approximate Message Passing Algorithm},
  booktitle = {Proc. 44th Annu. Conf. Inf. Sci. Syst. (CISS)},
  pages     = {1--7},
  year      = {2010},
  doi       = {10.1109/CISS.2010.5464887}
}

@article{Javanmard_2013,
  author  = {Javanmard, Adel and Montanari, Andrea},
  title   = {State Evolution for General Approximate Message Passing Algorithms, With Applications to Spatial Coupling},
  journal = {Inf. Inference: J. IMA},
  volume  = {2},
  number  = {2},
  pages   = {115--144},
  year    = {2013},
  doi     = {10.1093/imaiai/iat004}
}

@article{Donoho_2009_SE,
  author  = {Donoho, David L. and Maleki, Arian and Montanari, Andrea},
  title   = {Message-Passing Algorithms for Compressed Sensing},
  journal = {Proc. Nat. Acad. Sci.},
  volume  = {106},
  number  = {45},
  pages   = {18914--18919},
  year    = {2009},
  doi     = {10.1073/pnas.0909892106}
}

@inproceedings{Rangan_2017,
  author    = {Rangan, Sundeep and Schniter, Philip and Fletcher, Alyson K.},
  title     = {Vector Approximate Message Passing},
  booktitle = {Proc. IEEE Int. Symp. Inf. Theory (ISIT)},
  pages     = {1588--1592},
  year      = {2017},
  doi       = {10.1109/ISIT.2017.8006797}
}

@article{Cespedes_2014,
  author  = {C{\'e}spedes, Javier and Olmos, Pablo M. and S{\'a}nchez-Fern{\'a}ndez, Matilde and Perez-Cruz, Fernando},
  title   = {Expectation Propagation Detection for High-Order High-Dimensional {MIMO} Systems},
  journal = {IEEE Trans. Commun.},
  volume  = {62},
  number  = {8},
  pages   = {2840--2849},
  year    = {2014},
  doi     = {10.1109/TCOMM.2014.2332349}
}

@misc{shrestha2026ramp,
  author       = {Shrestha, Shreesal and Rexhepi, Getuar and Ranasinghe, Kuranage Roche Rayan and Rou, Hyeon Seok and de Abreu, Giuseppe Thadeu Freitas},
  title        = {Regularized Approximate Message Passing for Overloaded Discrete Linear Inversion},
  howpublished = {arXiv:2604.03717},
  year         = {2026}
}

@misc{Ranasinghe_2026OD,
  author       = {Ranasinghe, Kuranage Roche Rayan and de Abreu, Giuseppe Thadeu Freitas},
  title        = {Orbital Detection},
  howpublished = {arXiv:2608.09362},
  year         = {2026}
}

@misc{Ranasinghe_2026ODME,
  author       = {Ranasinghe, Kuranage Roche Rayan and Takahashi, Takumi and de Abreu, Giuseppe Thadeu Freitas},
  title        = {Orbital Detection: On Maximum-Entropy Priors},
  howpublished = {arXiv:2609.21466},
  year         = {2026}
}

@article{Tanahashi_2011,
  author  = {Tanahashi, Makoto and Ochiai, Hideki},
  title   = {A New Reduced-Complexity Conditional-Mean Based {MIMO} Signal Detection Using Symbol Distribution Approximation Technique},
  journal = {IEEE Trans. Signal Process.},
  volume  = {59},
  number  = {11},
  pages   = {5644--5651},
  year    = {2011},
  doi     = {10.1109/TSP.2011.2163064}
}

@misc{Suresh_2026,
  author       = {Suresh, Sweta and Michon, Arthur and Poulliat, Charly and Guillaud, Maxime and Goursaud, Claire},
  title        = {Leveraging von {Mises} Message-Passing for Massive {MIMO} Detection},
  howpublished = {arXiv:2607.16686},
  year         = {2026}
}

@article{Iimori_2021_IDLS,
  author  = {Iimori, Hiroki and de Abreu, Giuseppe Thadeu Freitas and Hara, Takanori and Ishibashi, Koji and Stoica, R{\u{a}}zvan-Andrei and Gonz{\'a}lez G., David and Gonsa, Osvaldo},
  title   = {Robust Symbol Detection in Large-Scale Overloaded {NOMA} Systems},
  journal = {IEEE Open J. Commun. Soc.},
  volume  = {2},
  pages   = {512--533},
  year    = {2021},
  doi     = {10.1109/OJCOMS.2021.3064983}
}

@article{Gilliam_2021,
  author  = {Gilliam, Austin and Woerner, Stefan and Gonciulea, Constantin},
  title   = {{Grover} Adaptive Search for Constrained Polynomial Binary Optimization},
  journal = {Quantum},
  volume  = {5},
  pages   = {428},
  year    = {2021},
  doi     = {10.22331/q-2021-04-08-428}
}

@article{Ishikawa_2021_IM,
  author  = {Ishikawa, Naoki},
  title   = {Quantum Speedup for Index Modulation},
  journal = {IEEE Access},
  volume  = {9},
  pages   = {111114--111124},
  year    = {2021},
  doi     = {10.1109/ACCESS.2021.3103207}
}

@inproceedings{Yukiyoshi_2024,
  author    = {Yukiyoshi, Kein and Mikuriya, Taku and Rou, Hyeon Seok and de Abreu, Giuseppe Thadeu Freitas and Ishikawa, Naoki},
  title     = {{Grover} Adaptive Search for Maximum Likelihood Detection of Generalized Spatial Modulation},
  booktitle = {Proc. IEEE 100th Veh. Technol. Conf. (VTC2024-Fall)},
  pages     = {1--5},
  year      = {2024},
  doi       = {10.1109/VTC2024-Fall63153.2024.10757890}
}

@misc{DVBS2X,
  author       = {{ETSI}},
  title        = {Digital Video Broadcasting ({DVB}); {Second} Generation Framing Structure, Channel Coding and Modulation Systems for Broadcasting, Interactive Services, News Gathering and Other Broadband Satellite Applications; {Part} 2: {DVB-S2} Extensions ({DVB-S2X})},
  howpublished = {ETSI EN 302 307-2 V1.1.1},
  month        = oct,
  year         = {2014}
}

\end{document}